\documentclass[11pt,letterpaper]{article}

\usepackage[margin=1in]{geometry}
\usepackage{microtype}
\usepackage{amsmath,amsfonts,amssymb,amsthm}
\usepackage{thm-restate}

\usepackage{xcolor}
\usepackage[
    hypertexnames=false,
    colorlinks=true,
    linkcolor=blue,
    citecolor=blue,
    urlcolor=blue
]{hyperref}

\theoremstyle{plain}
\newtheorem{theorem}{Theorem}[section]
\newtheorem{proposition}[theorem]{Proposition}
\newtheorem{lemma}[theorem]{Lemma}
\newtheorem{corollary}[theorem]{Corollary}

\newenvironment{proofof}[1]{\begin{proof}[Proof of #1]}{\end{proof}}

\newcommand{\eps}{\epsilon}
\newcommand{\E}{\mathbb{E}}
\newcommand{\poly}{\operatorname{poly}}
\newcommand{\EOL}{\mbox{\textup{\fontencoding{T1}\textsc{End-of-Line}}}}
\newcommand{\classPPAD}{\mathsf{PPAD}}
\newcommand{\Hist}{\mathcal{H}_{n-1}^{k}}

\title{Settling the Complexity of Computing\\Approximate Nash Equilibria in Anonymous Games}
\author{
Yu Cheng\thanks{Brown University.
\nolinkurl{yu_cheng@brown.edu}.}
}
\date{}

\begin{document}

\maketitle

\begin{abstract}
We study the complexity of computing approximate Nash equilibria in anonymous games, where each player's payoff depends only on their own action and the number of other players choosing each action.
It is known that an $\eps$-approximate Nash equilibrium can be computed in polynomial time when $\eps$ is constant (for every constant number of actions), whereas finding one is $\classPPAD$-complete when $\eps$ is exponentially small in the number of players (even for $5$ actions).
A~longstanding question is whether this problem admits a fully polynomial-time approximation scheme (FPTAS), which runs in time polynomial in both the input size and $1/\eps$.
We show that if an FPTAS exists for every constant number of actions, then every problem in $\classPPAD$ can be solved in time $O(2^{s^\delta})$ for every constant $\delta > 0$, where $s$ is the input size.
\end{abstract}

\section{Introduction}
\label{sec:intro}

In an \emph{anonymous game}, each player's payoff depends only on their own action and on how many other players choose each action.
Different players may have different payoff functions.
Anonymous games are well studied in the economics literature (see, e.g.,~\cite{Milchtaich96,Blonski99,Blonski00,Blonski05}) and arise in settings such as traffic routing, voting, and auctions.
In this paper, we study the problem of computing an \emph{$\eps$-approximate Nash equilibrium} ($\eps$-ANE), a mixed strategy profile in which no player can gain more than $\eps$ in expectation by deviating unilaterally.

The computational complexity of this problem has received considerable attention over the past two decades.
We consider $n$-player anonymous games with a constant number $k$ of actions and payoffs in $[0,1]$.
A central question is how the time required to compute an $\eps$-ANE depends on~$1/\eps$.
On the algorithmic side, a long line of work~\cite{DaskalakisP07,DaskalakisP08,Daskalakis08,DaskalakisP09,DaskalakisP15,DiakonikolasKS16b} developed increasingly efficient polynomial-time algorithms for every constant $\eps > 0$, culminating in algorithms that run in time polynomial in the input size and quasipolynomial in $1/\eps$~\cite{DaskalakisDKT16,DiakonikolasKS16a}.
A~second line of work~\cite{GoldbergT17,ChengDS17} gave polynomial-time algorithms for $\eps = n^{-(1-c)}$ for any constant $c > 0$.
On the hardness side, the problem is known to be $\classPPAD$-complete when $\eps$ is exponentially small in $n$, even for $k = 5$~\cite{ChenDO15}.

These results leave open whether there is a \emph{fully polynomial-time approximation scheme} (FPTAS) for this problem, i.e., an algorithm that computes an $\eps$-ANE in time polynomial in the input size and $1/\eps$.
An FPTAS exists if and only if an $n^{-(1+c)}$-ANE can be computed in polynomial time for some constant $c > 0$~\cite{ChengDS17}.
On the other hand, an $\eps$-ANE can already be computed in quasipolynomial time for every inverse-polynomial $\eps$, so $\classPPAD$-hardness for any such $\eps$ would put all of $\classPPAD$ in quasipolynomial time~\cite{DaskalakisDKT16}.
In this paper, we address this longstanding open question~\cite{Daskalakis08Thesis,DaskalakisP15,ChenDO15,DiakonikolasKS16a,GoldbergT17,ChengDS17}:
\begin{center}
\itshape
Is there an FPTAS for computing Nash equilibria in anonymous games?
\end{center}

\subsection{Our Results}
\label{sec:results}

Our main results are a new reduction from polymatrix games to anonymous games, and its implications for computing approximate equilibria in anonymous games.

\begin{theorem}[Polymatrix-to-anonymous reduction]
\label{thm:reduction}
Fix any constant $k \ge 4$.
Given an $n$-player $2$-action polymatrix game with pairwise payoffs in $[0,1]$ and an accuracy $0 < \eta \le 1$, one can construct an $n$-player $k$-action anonymous game with payoffs in $[0,1]$ and an accuracy $0 < \eps \le 1$ such that every $\eps$-ANE of the anonymous game yields an $\eta$-ANE of the polymatrix game.
Moreover,
\[
\ln(1/\eps)
= O\bigl( n^{1/(k-2)} \log n + \log(1/\eta) \bigr),
\]
and constructing the anonymous game and recovering an $\eta$-ANE both take polynomial time.
\end{theorem}

The strength of such a reduction depends on how large we can take $\eps$ as a function of $n$ and $k$ for constant $\eta$.
The reduction of Chen, Durfee, and Orfanou~\cite{ChenDO15} uses $n + 2$ players, $5$ actions, and $\eps = 2^{-\Omega(n)}$.
Our reduction uses $n$ players, $k$ actions, and $\eps = 2^{-\widetilde O(n^{1/(k-2)})}$.\footnote{Throughout this paper, we write $\widetilde O(\cdot)$ and $\widetilde \Omega(\cdot)$ to hide logarithmic factors in their arguments.}
Consequently, the $\poly(1/\eps)$ factor in the running time of an FPTAS would be subexponential in $n$ for every $k \ge 4$, and the exponent $1/(k-2)$ decreases to zero as $k$ grows.

Rubinstein~\cite{Rubinstein18} showed that for some constant $\eta_0 > 0$, computing an $\eta_0$-ANE of a $2$-action polymatrix game is $\classPPAD$-hard.
Combined with Theorem~\ref{thm:reduction}, this implies that an FPTAS for anonymous games would yield much faster algorithms for $\classPPAD$-complete problems.

\begin{corollary}
\label{cor:ppad}
Suppose that for every constant $k$, there is an FPTAS for computing Nash equilibria in anonymous games with $k$ actions.
Then for every constant $\delta > 0$, every problem in $\classPPAD$ can be solved in time $O(2^{s^\delta})$, where $s$ is the input size.\footnote{Corollary~\ref{cor:ppad} and Theorem~\ref{thm:eol} hold when the algorithms in the hypothesis and the conclusion are either both deterministic or both randomized, because all reductions used in their proofs are deterministic.}
\end{corollary}

For comparison, the fastest known algorithm for the $\classPPAD$-complete problem \EOL{} runs in time $2^{s^{1-o(1)}}$.
Corollary~\ref{cor:ppad} provides evidence that for some constant $k$, there is no FPTAS for computing Nash equilibria in $k$-action anonymous games.

The implications of Theorem~\ref{thm:reduction} extend beyond the FPTAS question to quasipolynomial-time algorithms.
For every constant $k$ and every inverse-polynomial $\eps$, the algorithm of Diakonikolas, Kane, and Stewart~\cite{DiakonikolasKS16a} computes an $\eps$-ANE of an $n$-player $k$-action anonymous game of input size $L$ in time $\exp\bigl(O((\log L)^k)\bigr)$.
The following theorem shows that reducing the exponent from $k$ to any constant below $k-2$ would yield a faster algorithm for \EOL{}.

\begin{theorem}
\label{thm:eol}
Fix any constants $k \ge 4$, $\gamma \ge 1$, and $c > 0$.
Suppose that an $n^{-(1+c)}$-ANE can be computed in time $\exp\bigl(O((\log L)^\gamma)\bigr)$ for any $n$-player $k$-action anonymous game of input size $L$.
Then \EOL{} can be solved in time $2^{\widetilde O(s^{\gamma/(k-2)})}$ on instances of description length $s$.
\end{theorem}

\paragraph{Concurrent work.}
In concurrent and independent work, Liu~\cite{Liu26} studied the complexity of computing approximate Nash equilibria in anonymous games.
It follows from their work that there is no FPTAS for $3$-action anonymous games unless \EOL{} can be solved in time $2^{\widetilde O(\sqrt{s})}$ on instances of description length $s$.\footnote{The implication we state follows from tracking the parameters of the reduction in~\cite[Section~4]{Liu26}.}
To rule out an FPTAS under this assumption, Liu's result uses only $3$ actions and an $n^{-1}$-ANE, whereas ours uses $4$ actions and an $n^{-(1+c)}$-ANE.
On the other hand, our results quantify how the implied running time for \EOL{} improves as the number of actions grows.
This allows us to rule out an FPTAS under a substantially weaker assumption (Corollary~\ref{cor:ppad}).
We compare our techniques with Liu's and discuss their results further in Section~\ref{sec:related}.

\subsection{Our Techniques}
\label{sec:techniques}

The main challenge in simulating a polymatrix game using an anonymous game is that a player's payoff can depend on what each individual opponent does, whereas in an anonymous game it depends on the histogram of their opponents' actions.
To obtain a stronger reduction, we need a more effective way to estimate an opponent's polymatrix mixed strategy from the histogram.

We illustrate the main technical idea of the paper through two puzzles.

\paragraph{The first puzzle.}
Suppose there are $n$ players, each with a coin.
Player $i$'s coin comes up heads with unknown probability $y_i$.
We would like to estimate each $y_i$, but we can only see how many coins come up heads.
This is impossible when the coins are indistinguishable.

To help us, the players agree to let us choose probabilities $p_1, \ldots, p_n$, and then each player $i$ puts their coin in a shared box with probability $p_i$ and flips it with probability $1 - p_i$.
We observe only the number $B$ of coins in the box and the number $H$ of heads.
Our goal is to construct functions $f_i$ such that $\E[f_i(B,H)] = y_i$ for every $i$ and all $y_1, \ldots, y_n \in [0,1]$.

We must choose distinct probabilities $p_1, \ldots, p_n$.
Otherwise, swapping the coins of two players with the same $p_i$ would not affect the distribution of our observations.

By linearity of expectation, $\E[H] = \sum_{j=1}^n (1 - p_j) y_j$.
In fact, for any univariate polynomial $\phi$, we can construct a function of $B$ and $H$ whose expected value is
\[
  \sum_{j=1}^n (1 - p_j) y_j \phi(p_j).
\]
For example, for $\phi(z) = z^2$, we can estimate $\sum_{j=1}^n (1 - p_j) y_j p_j^2$ using $H$, $HB$, and $HB^2$.
In general, we construct such a function using moments and generating functions (see Section~\ref{sec:decoder}).

To estimate $y_i$, we take the Lagrange interpolation polynomial
\[
  L_i(z) = \prod_{j \ne i} \frac{z - p_j}{p_i - p_j},
\]
which evaluates to $1$ at $p_i$ and $0$ at $p_j$ for every $j \ne i$.
Consequently, taking $\phi = L_i$, we can estimate $\sum_{j=1}^n (1 - p_j) y_j L_i(p_j) = (1 - p_i) y_i$.
Since $1 - p_i$ is known, we can estimate $y_i$, which solves the~puzzle.

It turns out that for our purposes, a key quantity in this solution is the degree of the polynomial~$L_i$.
Roughly speaking, the higher the degree of $L_i$, the higher the powers of $B$ we use to construct $f_i(B,H)$, and the larger $|f_i(B,H)|$ can be.
In our reduction, we use these estimates to construct the payoffs of an anonymous game, which we need to scale to $[0,1]$.
The larger $\max_{B,H}|f_i(B,H)|$~is, the more we need to scale down the payoffs, which in turn requires a smaller $\eps$ to recover an $\eta$-ANE of the polymatrix game.
Unfortunately, any polynomial satisfying the above interpolation conditions must have degree at least $n - 1$, since it has $n - 1$ distinct roots $p_j$ with $j \ne i$.

\paragraph{The second puzzle.}
Now suppose we have two boxes.
Player $i$ puts their coin in the first box with probability $p_i$, in the second box with probability $q_i$, and flips it with probability $1 - p_i - q_i$.
We observe only the numbers $B_1$ and $B_2$ of coins in the two boxes and the number $H$ of heads.
Can~we reduce the degree of the polynomials $L_i$?

The key idea is that with two boxes, we only need the pairs $(p_i,q_i)$ to be distinct.
Even~if~$p_i = p_j$, we can still distinguish players $i$ and $j$ as long as $q_i \ne q_j$.

As in the first puzzle, for any bivariate polynomial $\phi$, we can construct a function of $B_1$,~$B_2$,~and~$H$ whose expected value is
\[
  \sum_{j=1}^n (1 - p_j - q_j) y_j \phi(p_j,q_j).
\]
We can choose any set $S$ of $\sqrt{n}$ values in $\left(0, \frac{1}{2}\right)$ and assign each player a distinct pair $(p_i,q_i) \in S \times S$.
To estimate $y_i$, we take the product of two univariate Lagrange interpolation polynomials,
\[
  L_i(z_1,z_2) = \prod_{p \in S \setminus \{p_i\}} \frac{z_1 - p}{p_i - p} \prod_{q \in S \setminus \{q_i\}} \frac{z_2 - q}{q_i - q},
\]
which satisfies $L_i(p_i,q_i) = 1$ and $L_i(p_j,q_j) = 0$ for every $j \ne i$.
Consequently, taking $\phi = L_i$, we can estimate $(1 - p_i - q_i) y_i$ and hence $y_i$.
This reduces the degree of $L_i$ from $n - 1$ to $2(\sqrt{n} - 1)$.

In our reduction, we construct a $k$-action anonymous game and use $2$ actions for heads and tails, and the remaining actions for $k - 2$ boxes.
This reduces the degree of the interpolation polynomials from $n - 1$ to $O(k n^{1/(k-2)})$.
This is where the $n^{1/(k-2)}$ in Theorem~\ref{thm:reduction} comes from.

\subsection{Related Work}
\label{sec:related}

\paragraph{Hardness of computing equilibria in anonymous games.}
Daskalakis and Papadimitriou conjectured~\cite{DaskalakisP15} that computing an exact Nash equilibrium of an anonymous game is $\classPPAD$-hard even when the number of actions is constant.
Chen, Durfee, and Orfanou~\cite{ChenDO15} showed that computing an $\eps$-ANE of a $5$-action anonymous game is $\classPPAD$-complete when $\eps$ is exponentially small in the number of players.\footnote{The original construction in~\cite{ChenDO15} uses $7$ actions, but $3$ of them can be merged into one as noted in~\cite{ChengDS17}.}
For inverse-polynomial $\eps$ and a constant number of actions, Cheng,~Diakonikolas, and Stewart~\cite{ChengDS17} showed that the problems of computing an $n^{-c}$-ANE for different constants $c > 1$ are polynomial-time equivalent.

In concurrent and independent work, Liu~\cite{Liu26} showed that if \EOL{} requires time~$2^{\widetilde\Omega(s)}$ on instances of description length $s$, then computing a $(1/n)$-ANE of an $n$-player $3$-action anonymous game requires time $n^{(\ln n)^{1-o(1)}}$.
Both Liu's reduction and ours start from $2$-action polymatrix games, as in~\cite{ChenDO15}.
The two reductions share the idea of using the probabilities of multiple actions to distinguish the players, which reduces the degree of the interpolation polynomials.
Liu's $3$-action reduction first converts the polymatrix game into a system of cubic equations.
Liu then encodes each variable as a small shift in probability between the two actions used to distinguish the players, and estimates its value using Hermite interpolation.
We give a more direct reduction in which each player of the anonymous game simulates the corresponding player of the polymatrix game.
We~use~$k - 2$ actions to distinguish the players and the remaining two to encode each player's polymatrix mixed strategy, which we can estimate using only Lagrange interpolation.
We further observe that each additional action provides another dimension for interpolation, which leads to stronger conditional lower bounds as the number of actions grows.

Liu~\cite{Liu26} proved two other hardness results for anonymous games with few actions:
When~$\eps$ is exponentially small in the number of players, computing an $\eps$-ANE is $\classPPAD$-complete even with~$2$~actions.
Computing an exact Nash equilibrium is $\mathsf{FIXP}$-complete even with $3$ actions (see~\cite{EtessamiY10} for the definition of $\mathsf{FIXP}$).

\paragraph{Algorithms for computing equilibria in anonymous games.}
Daskalakis and Papadimitriou \cite{DaskalakisP07,DaskalakisP08} gave the first PTAS for computing Nash equilibria in anonymous games, which runs in time $n^{(1/\eps)^{O(k)}}$ for any constant number $k$ of actions.\footnote{When stating running times in this paragraph, we ignore the dependence on the bit length of the payoffs.}
For $k = 2$ actions, the running time was successively improved to $\poly(n)(1/\eps)^{O(1/\eps^2)}$~\cite{Daskalakis08}, $\poly(n)\exp\bigl(O(\log^3(1/\eps))\bigr)$~\cite{DaskalakisP09}, and $\poly(n)\exp\bigl(O(\log^2(1/\eps))\bigr)$~\cite{DiakonikolasKS16b}.
For every constant $k \ge 3$, two independent works obtained running times $\poly(n)\exp\bigl(O(\log^{k+2}(1/\eps))\bigr)$~\cite{DaskalakisDKT16} and $\poly(n)\exp\bigl(O(\log^k(1/\eps))\bigr)$~\cite{DiakonikolasKS16a}.

Goldberg and Turchetta~\cite{GoldbergT17} showed that an $O(n^{-1/4})$-ANE can be computed in polynomial time for $2$ actions.
Cheng, Diakonikolas, and Stewart~\cite{ChengDS17} showed that for any constant number of actions, an $n^{-c}$-ANE can be computed in polynomial time for every constant $0 < c < 1$, and conjectured that quasipolynomial time is necessary for some constant $c > 1$.

Under a mixed strategy profile, the histogram of the players' actions follows a Poisson multinomial distribution (PMD).
Many of the algorithms above search over an $\eps$-cover of all PMDs in total variation distance.
This approach cannot lead to an FPTAS, because any such cover has size at~least quasipolynomial in $1/\eps$~\cite{DaskalakisDKT16,DiakonikolasKS16a}, even for $2$ actions~\cite{DiakonikolasKS16b}.
The algorithm of~\cite{ChengDS17} instead uses a polynomial-size cover of high-variance PMDs.
The cover-size lower bounds in~\cite{DaskalakisDKT16,DiakonikolasKS16a} use the invertibility of tensor products of Vandermonde matrices, which is closely related to the multivariate Lagrange interpolation we use to distinguish the players.

\paragraph{Fine-grained complexity and other related work.}
For two-player $N$-action games, Lipton, Markakis, and Mehta~\cite{LiptonMM03} showed that an $\eps$-ANE can be computed in time $N^{O((\log N)/\eps^2)}$.
Rubinstein~\cite{Rubinstein16} showed that if \EOL{} requires time $2^{\widetilde\Omega(s)}$ on instances of description length $s$, then this running time is essentially optimal for some constant $\eps > 0$.
Golowich~\cite{Golowich26} extended this to all smaller $\eps = \omega(1/\sqrt{N})$, also assuming the PCP for $\classPPAD$ conjecture~\cite{BabichenkoPR16}.
Computing an $\eps$-ANE is $\classPPAD$-complete for exponentially small $\eps$ in three-player games~\cite{DaskalakisGP09}, for inverse-polynomial $\eps$ in two-player games~\cite{ChenDT09}, and for some constant $\eps > 0$ in $2$-action polymatrix games~\cite{Rubinstein18,DeligkasFHM24}.
Two-player games of constant rank and tree polymatrix games with a constant number of actions admit an FPTAS~\cite{KannanT10,OrtizI17}, even though computing their exact Nash equilibria is $\classPPAD$-hard~\cite{Mehta18,DeligkasFS20}.

Anonymous games with a constant number of actions admit an FPTAS if the number of different payoff functions is also constant~\cite{DaskalakisSVV09}.
For $2$ actions and linear payoff functions, an exact Nash equilibrium can be computed in polynomial time~\cite{FasoulakisMPSY26}.
Other work studies pure and correlated equilibria of anonymous games~\cite{BrandtFH09,PapadimitriouR08}, approximate pure equilibria of Lipschitz games~\cite{DaskalakisP07,AzrieliS13,GoldbergK23}, and the query complexity of $\eps$-ANEs~\cite{GoldbergT17,GoldbergMW19,ChenCT17}.

\section{Preliminaries}
\label{sec:prelim}

In this paper, $n \ge 2$ denotes the number of players in a game, and the players are numbered~$1, \ldots, n$.
In a game with $k$ actions, all players have the same action set $\{0, 1, \ldots, k - 1\}$.
A \emph{mixed strategy}~$x_i$ for player $i$ is a probability distribution over the actions.
We write $x_i(a)$ for the probability that player $i$ plays action $a$.
A \emph{mixed strategy profile} $x = (x_1, \ldots, x_n)$ consists of a mixed strategy for each player, and the players choose their actions independently.
We write $x_{-i}$ for the mixed strategies of all players other than $i$.

For a vector $z$, we write $\|z\|_1$ for its $\ell_1$-norm.
The \emph{total variation distance} between two probability distributions $p$ and $q$ over the same finite set is $d_{\mathrm{TV}}(p, q) = \frac{1}{2}\|p - q\|_1$.

\paragraph{Anonymous games.}
In an $n$-player $k$-action \emph{anonymous game}, each player's payoff depends only on their own action and on the \emph{histogram} of the other players' actions.
We write this histogram as $h = (h_0, \ldots, h_{k-1})$, where $h_a$ is the number of other players who play action $a$.
We denote the set of possible histograms by
\[
\Hist = \biggl\{ h \in \mathbb{Z}_{\ge 0}^k : \sum_{a=0}^{k-1} h_a = n - 1 \biggr\}.
\]
For each player $i$, action $a$, and histogram $h \in \Hist$, the game specifies a payoff $u_i(a, h) \in [0,1]$.

For a mixed strategy profile $x$, let $H_{-i}$ be the random histogram of the actions of the players other than $i$.
Player $i$'s expected payoffs from action $a$ and from mixed strategy $x_i$ are, respectively,
\[
u_i(a, x_{-i}) = \E\!\left[u_i(a, H_{-i})\right]
\qquad \text{and} \qquad
u_i(x_i, x_{-i}) = \sum_{a=0}^{k-1} x_i(a) u_i(a, x_{-i}).
\]
For any function $f$ of an action and a histogram, we similarly write $f(a, x_{-i}) = \E[f(a, H_{-i})]$.

\paragraph{Polymatrix games.}
In a \emph{polymatrix game}, each pair of players plays a two-player game, and each player uses the same action against all their opponents.
When players $i$ and $j$ choose actions~$a_i$ and~$a_j$, their pairwise payoffs are $P_{ij}(a_i, a_j)$ and $P_{ji}(a_j, a_i)$, respectively.
We assume that each pairwise payoff lies in $[0,1]$.
Each player's total payoff is the sum of their $n - 1$ pairwise payoffs.

In this paper, we consider only $2$-action polymatrix games.
We represent a mixed strategy profile by a vector $y \in [0,1]^n$, where $y_i$ is the probability that player $i$ plays action $1$.
Player $i$'s expected payoff from action $a \in \{0,1\}$ is
\begin{equation}
\label{eq:polymatrix-payoff}
P_i(a, y_{-i}) = \sum_{j \ne i} \Bigl( (1 - y_j) P_{ij}(a, 0) + y_j P_{ij}(a, 1) \Bigr).
\end{equation}
Player $i$'s expected payoff under $y$ is $P_i(y_i, y_{-i}) = (1 - y_i) P_i(0, y_{-i}) + y_i P_i(1, y_{-i})$.

\paragraph{Approximate Nash equilibria.}
A mixed strategy profile is a \emph{Nash equilibrium} if no player can increase their expected payoff by unilaterally deviating.
For $\eps \ge 0$, a mixed strategy profile is an \emph{$\eps$-approximate Nash equilibrium} ($\eps$-ANE) if the gain from any unilateral deviation is at most $\eps$.

Concretely, in a $k$-action anonymous game, $x$ is an $\eps$-ANE if
\[
\max_{a \in \{0, \ldots, k - 1\}} u_i(a, x_{-i}) - u_i(x_i, x_{-i}) \le \eps
\qquad \text{for every player } i.
\]
In a $2$-action polymatrix game, $y$ is an $\eta$-ANE if
\[
\max_{a \in \{0,1\}} P_i(a, y_{-i}) - P_i(y_i, y_{-i}) \le \eta
\qquad \text{for every player } i.
\]

\paragraph{Input size and bit complexity.}
We represent both anonymous games and polymatrix games by listing all payoff entries explicitly.
Since $|\Hist| = \binom{n+k-2}{k-1} \le n^{k-1}$, an $n$-player $k$-action anonymous game has $kn|\Hist| \le kn^k$ payoff entries.
All numerical inputs and outputs are rational numbers encoded in binary.
We measure input sizes in bits and running times in the standard bit model.

\paragraph{\boldmath \EOL{} and $\classPPAD$.}
An instance of \EOL{}~\cite{DaskalakisGP09} consists of two Boolean circuits $S, P \colon \{0,1\}^b \to \{0,1\}^b$, the \emph{successor} and \emph{predecessor} circuits, satisfying $P(0^b) = 0^b \ne S(0^b)$.
These circuits define a directed graph on $\{0,1\}^b$ with an edge from $u$ to $v$ if and only if $S(u) = v$ and $P(v) = u$.
Every vertex has at most one outgoing edge and at most one incoming edge.
A \emph{solution} is a vertex with no outgoing edge, or a vertex other than $0^b$ with no incoming edge.
Because $0^b$ has no incoming edge, the path starting at $0^b$ must end at a vertex with no outgoing edge.
The \emph{description~length} of the instance is the number of bits used to encode $S$ and $P$.

A \emph{search problem} specifies a set of solutions for each instance.
A \emph{polynomial-time reduction} from a search problem $A$ to a search problem $B$ consists of two polynomial-time algorithms.
The first algorithm maps each instance of $A$ to an instance of $B$.
Given the instance of $A$ and any solution to the constructed instance of $B$, the second algorithm recovers a solution to the original instance.
A search problem belongs to $\classPPAD$~\cite{Papadimitriou94} if its solutions have length polynomial in the input size and can be verified in polynomial time, and it has a polynomial-time reduction to \EOL{}.

\section{From Polymatrix Games to Anonymous Games}
\label{sec:reduction}

In this section, we prove Theorem~\ref{thm:reduction}.
Fix a constant $k \ge 4$.
Given an $n$-player $2$-action polymatrix game, we construct an $n$-player $k$-action anonymous game such that every approximate equilibrium of the anonymous game yields an approximate equilibrium of the polymatrix game.

Section~\ref{sec:setup} describes how to encode each mixed strategy profile of the polymatrix game as a mixed strategy profile of the anonymous game.
Section~\ref{sec:decoder} shows that under this encoding, each player's polymatrix strategy is the expectation of a function of the action histogram observed by any other player.
Section~\ref{sec:game} defines the payoffs of the anonymous game to simulate the polymatrix payoffs and enforce the encoding.
Section~\ref{sec:forcing} shows that every approximate equilibrium of the anonymous game is close to the encoding of some polymatrix strategy profile.
Section~\ref{sec:composition} shows that this polymatrix strategy profile is an approximate equilibrium, completing the proof of Theorem~\ref{thm:reduction}.

\subsection{Encoding and Decoding Polymatrix Strategies}
\label{sec:setup}

Actions $0$ and $1$ of the anonymous game correspond to the two actions of the polymatrix game.
We call actions $2, \ldots, k - 1$ the \emph{extra actions}.
Let $d = k - 2$ be the number of extra actions.
In~the encoding of a polymatrix mixed strategy profile $y$, player $i$ plays each extra action $\ell$ with probability~$p_{i,\ell}$, which does not depend on $y$.
Player $i$ splits the remaining probability between actions $0$ and $1$ according to $y_i$.

We choose the probabilities $p_{i,\ell}$ as follows.
Let
\[
m = \lceil n^{1/d} \rceil
\qquad \text{and} \qquad
S = \left\{ \frac{m}{4dm}, \frac{m+1}{4dm}, \ldots, \frac{2m-1}{4dm} \right\}.
\]
Since $|S^d| = m^d \ge n$, we can assign each player $i$ a distinct vector $p_i = (p_{i,2}, \ldots, p_{i,k-1}) \in S^d$.
Let
\[
b_i = 1 - \sum_{\ell=2}^{k-1} p_{i,\ell}
\]
be player $i$'s remaining probability on actions $0$ and $1$.
Since $S \subseteq \left[\frac{1}{4d}, \frac{1}{2d}\right]$, we have $b_i \ge \frac{1}{2}$.

Formally, the \emph{encoding} of a polymatrix mixed strategy profile $y \in [0,1]^n$ is the anonymous mixed~strategy~profile~$x$ where
\begin{align*}
x_i(0) &= b_i (1 - y_i),\\
x_i(1) &= b_i y_i,\\
x_i(\ell) &= p_{i,\ell} \quad \text{for } 2 \le \ell \le k - 1.
\end{align*}
Conversely, let $x$ be an anonymous mixed strategy profile with $x_i(0) + x_i(1) > 0$ for every player $i$.
The \emph{decoding} of $x$ is the polymatrix mixed strategy profile $y$ where
\[
y_i = \frac{x_i(1)}{x_i(0) + x_i(1)}.
\]
That is, $y_i$ is the conditional probability that player $i$ plays action $1$, given that they play action~$0$~or~$1$.

\subsection{Estimating an Opponent's Polymatrix Strategy from the Histogram}
\label{sec:decoder}

We show that under the encoding of a polymatrix mixed strategy profile $y$, each player $i$ can use the histogram they observe in the anonymous game to estimate $y_j$ for every opponent $j$.

\begin{proposition}
\label{prop:decoder}
For all distinct players $i$ and $j$, there is a function $\widehat y_{ij} \colon \Hist \to \mathbb{R}$ such that
\begin{itemize}
\item[(a)] for every polymatrix mixed strategy profile $y \in [0,1]^n$, if the players play the encoding of $y$ defined in Section~\ref{sec:setup}, then
\[
\E[\widehat y_{ij}(H_{-i})] = y_j,
\]
where $H_{-i}$ is the random histogram of the actions of the players other than $i$, and
\item[(b)] $\displaystyle \max_{h \in \Hist} |\widehat y_{ij}(h)| \le \exp\bigl(O(kn^{1/(k-2)} \log(kn))\bigr)$.
\end{itemize}
\end{proposition}

\begin{proof}
Throughout this proof, we fix a player $i$ and write $H = H_{-i}$.
All expectations in this proof are taken under the encoding of a polymatrix mixed strategy profile $y$.

For every polynomial $\phi \colon \mathbb{R}^d \to \mathbb{R}$ in the variables $z = (z_2, \ldots, z_{k-1})$, we will construct a function $f_\phi \colon \Hist \to \mathbb{R}$ such that, under the encoding of every $y \in [0,1]^n$,
\[
\E[f_\phi(H)] = \sum_{r \ne i} b_r y_r \phi(p_r).
\]
For a player $j \ne i$, we will choose $\phi$ by interpolation so that $\phi(p_j) = 1$ and $\phi(p_r) = 0$ for every $r \notin \{i,j\}$.
The right-hand side then equals $b_j y_j$, so taking $\widehat y_{ij} = f_\phi/b_j$ gives $\E[\widehat y_{ij}(H)] = y_j$.
By~linearity, it suffices to construct $f_\phi$ for every monomial $\phi$.

\paragraph{\boldmath Warm-up: Monomials of degree at most $1$.}
For $\phi(z) = 1$, take $f_1(h) = h_1$.
Since $H_1$ is the number of opponents who play action $1$, and each opponent $r$ plays action $1$ with probability $b_r y_r$,
\[
\E[f_1(H)] = \E[H_1] = \sum_{r \ne i} b_r y_r.
\]

For $\phi(z) = z_\ell$, where $\ell$ is an extra action, take
\[
f_{z_\ell}(h) = h_1 \biggl( \sum_{t \ne i} p_{t,\ell} - h_\ell \biggr).
\]
If opponent $r$ plays action $1$, they cannot play action $\ell$, so the expected number of opponents playing action $\ell$ drops by exactly $p_{r,\ell}$.
The product $H_1 H_\ell$ counts ordered pairs of opponents $(r, t)$ in which $r$ plays action $1$ and $t$ plays action $\ell$.
Since the players play independently,
\[
\E[H_1 H_\ell] = \sum_{r \ne i} b_r y_r \sum_{t \notin \{i, r\}} p_{t,\ell}.
\]
Therefore,
\[
\E[f_{z_\ell}(H)]
= \biggl( \sum_{t \ne i} p_{t,\ell} \biggr) \E[H_1] - \E[H_1 H_\ell]
= \sum_{r \ne i} b_r y_r \biggl( \sum_{t \ne i} p_{t,\ell} - \sum_{t \notin \{i, r\}} p_{t,\ell} \biggr)
= \sum_{r \ne i} b_r y_r p_{r,\ell}.
\]

\paragraph{Part~(i): All monomials.}
Fix $\alpha = (\alpha_2, \ldots, \alpha_{k-1}) \in \mathbb{Z}_{\ge 0}^d$.
We write $|\alpha| = \sum_{\ell=2}^{k-1} \alpha_\ell$.
Consider the monomial $z^\alpha = \prod_{\ell=2}^{k-1} z_\ell^{\alpha_\ell}$ of degree $|\alpha|$.
We will construct a function $f_{z^\alpha} \colon \Hist \to \mathbb{R}$ such that
\[
\E[f_{z^\alpha}(H)] = \sum_{r \ne i} b_r y_r p_r^\alpha.
\]

In the warm-up, we computed $\E[H_1]$ and $\E[H_1 H_\ell]$ directly.
To extend this to higher moments, we look for a single generating function from which we can extract moments of every degree.
We~introduce formal variables $s$ and $w = (w_2, \ldots, w_{k-1})$, which we use only to read off coefficients.
We assign to each histogram $h$ the product
\[
(1 + s)^{h_1} \prod_{\ell=2}^{k-1} (1 - w_\ell)^{h_\ell}.
\]

We first compute its expectation.
Each opponent contributes a factor $1$ if they play action $0$, $1 + s$ if they play action $1$, and $1 - w_\ell$ if they play extra action $\ell$.
The expected contribution of opponent $r$ is
\[
b_r (1 - y_r) + b_r y_r (1 + s) + \sum_{\ell=2}^{k-1} p_{r,\ell} (1 - w_\ell)
= \biggl( b_r + \sum_{\ell=2}^{k-1} p_{r,\ell} \biggr) + b_r y_r s - p_r^\top w
= 1 - p_r^\top w + b_r y_r s.
\]
The opponents play independently, so
\[
\E\biggl[ (1 + s)^{H_1} \prod_{\ell=2}^{k-1} (1 - w_\ell)^{H_\ell} \biggr] = \prod_{r \ne i} \left( 1 - p_r^\top w + b_r y_r s \right).
\]

Comparing the coefficients of $s$ on both sides gives
\begin{equation}
\label{eq:s-coefficient}
\E\biggl[ H_1 \prod_{\ell=2}^{k-1} (1 - w_\ell)^{H_\ell} \biggr] = \sum_{r \ne i} b_r y_r \prod_{t \notin \{i, r\}} \left( 1 - p_t^\top w \right).
\end{equation}
As in the warm-up, the term for $r$ corresponds to opponent $r$ playing action $1$.
Since $r$ cannot then play any extra action, the product in this term is missing precisely the factor $1 - p_r^\top w$.

We next divide both sides of~\eqref{eq:s-coefficient} by $\prod_{t \ne i} (1 - p_t^\top w)$, which does not depend on the histogram $H$.
For each histogram $h$, let
\[
G_h(w) = \frac{h_1 \prod_{\ell=2}^{k-1} (1 - w_\ell)^{h_\ell}}{\prod_{t \ne i} (1 - p_t^\top w)}.
\]
Canceling the common factors in each term on the right-hand side gives
\begin{equation}
\label{eq:G}
\E[G_H(w)] = \sum_{r \ne i} \frac{b_r y_r}{1 - p_r^\top w}.
\end{equation}

We can now recover the desired moment $\sum_{r \ne i} b_r y_r p_r^\alpha$ from~\eqref{eq:G}.
Each reciprocal expands as a geometric series:
\[
\frac{1}{1 - p_r^\top w} = 1 + p_r^\top w + (p_r^\top w)^2 + \cdots.
\]
Since $w^\alpha$ has degree $|\alpha|$, only $(p_r^\top w)^{|\alpha|}$ contributes to the coefficient of $w^\alpha$ in this expansion.
To obtain $w^\alpha$ in $(p_r^\top w)^{|\alpha|}$, we choose $p_{r,\ell} w_\ell$ exactly $\alpha_\ell$ times for each $\ell$, giving the factor $\prod_{\ell=2}^{k-1} p_{r,\ell}^{\alpha_\ell} = p_r^\alpha$.
Therefore, by the multinomial theorem, the coefficient of $w^\alpha$ on the right-hand side of~\eqref{eq:G} is
\[
\frac{|\alpha|!}{\prod_\ell \alpha_\ell!} \sum_{r \ne i} b_r y_r p_r^\alpha.
\]
We take $f_{z^\alpha}(h)$ to be $\bigl(\prod_\ell \alpha_\ell!\bigr) / |\alpha|!$ times the coefficient of $w^\alpha$ in $G_h(w)$ for every histogram $h$.
Comparing the coefficients of $w^\alpha$ on both sides of~\eqref{eq:G} then gives
\[
\E[f_{z^\alpha}(H)] = \sum_{r \ne i} b_r y_r p_r^\alpha.
\]

\paragraph{Part~(ii): Isolating one opponent by interpolation.}
By Part~(i) and linearity, for every polynomial $\phi$ we have a function $f_\phi$ such that
\[
\E[f_\phi(H)] = \sum_{r \ne i} b_r y_r \phi(p_r).
\]

Fix a player $j \ne i$.
For player $i$ to estimate $y_j$, we construct a polynomial $L_j$ such that $L_j(p_j) = 1$ and $L_j(p_r) = 0$ for every $r \notin \{i,j\}$.
For each extra action $\ell$, let $S_\ell = \{ p_{r,\ell} : 1 \le r \le n \}$ be the set of values in coordinate $\ell$.
Define
\[
L_j(z) = \prod_{\ell=2}^{k-1} \ \prod_{\xi \in S_\ell \setminus \{p_{j,\ell}\}} \frac{z_\ell - \xi}{p_{j,\ell} - \xi}.
\]

At $z = p_j$, every factor equals $1$, so $L_j(p_j) = 1$.
For every $r \notin \{i,j\}$, the vectors $p_r$ and $p_j$ differ in some coordinate $\ell$, so $L_j$ has a factor with numerator $z_\ell - p_{r,\ell}$ and hence $L_j(p_r) = 0$.
Consequently, taking $\phi = L_j$ yields
\[
\E[f_{L_j}(H)] = \sum_{r \ne i} b_r y_r L_j(p_r) = b_j y_j,
\]
and the function $\widehat y_{ij} = f_{L_j}/b_j$ satisfies $\E[\widehat y_{ij}(H)] = y_j$.

\paragraph{\boldmath Part~(iii): Bounding the magnitude of $\widehat y_{ij}$.}
Write $L_j(z) = \sum_\alpha c_\alpha z^\alpha$.
By construction,
\[
\widehat y_{ij}(h) = \frac{1}{b_j} \sum_\alpha c_\alpha f_{z^\alpha}(h).
\]

We first bound $\sum_\alpha |c_\alpha|$.
Since $S_\ell \subseteq S$ and $|S| = m$, the polynomial $L_j$ is a product of at most $d(m - 1) \le dm$ linear factors, so $\deg(L_j) \le dm$.
Each factor has two coefficients, whose absolute values sum to $(1 + \xi)/|p_{j,\ell} - \xi| \le 8dm$, as $\xi \le 1$ and distinct elements of $S$ are at least $\frac{1}{4dm}$ apart.
The sum of the absolute values of the coefficients of a product of polynomials is at most the product of the corresponding sums for its factors, so
\[
\sum_\alpha |c_\alpha| \le (8dm)^{dm}.
\]

We next bound $|f_{z^\alpha}(h)|$ for $|\alpha| \le dm$.
Recall from Part~(i) that $f_{z^\alpha}(h)$ is the coefficient of $w^\alpha$ in $G_h(w)$ multiplied by $\bigl(\prod_\ell \alpha_\ell!\bigr) / |\alpha|! \le 1$, where
\[
G_h(w) = \frac{h_1 \prod_{\ell=2}^{k-1} (1 - w_\ell)^{h_\ell}}{\prod_{t \ne i} (1 - p_t^\top w)}.
\]
The coefficients of $(1 + w_\ell)^{h_\ell}$ are the absolute values of those of $(1 - w_\ell)^{h_\ell}$, and each geometric series $1/(1 - p_t^\top w)$ has nonnegative coefficients.
Hence $|f_{z^\alpha}(h)|$ is at most the coefficient of $w^\alpha$ in
\[
\frac{h_1 \prod_{\ell=2}^{k-1} (1 + w_\ell)^{h_\ell}}{\prod_{t \ne i} (1 - p_t^\top w)}.
\]
Set $w_\ell = \tau$ for every $\ell$.
The coefficient of $\tau^{|\alpha|}$ is then the sum of the coefficients of all monomials of degree $|\alpha|$.
Since all coefficients are nonnegative, it suffices to bound the coefficient of $\tau^{|\alpha|}$ in
\[
h_1 (1 + \tau)^{\sum_{\ell=2}^{k-1} h_\ell} \prod_{t \ne i} \frac{1}{1 - (1 - b_t)\tau},
\]
where we used $p_t^\top w = \bigl(\sum_\ell p_{t,\ell}\bigr) \tau = (1 - b_t)\tau$.
Apart from the factor $h_1 \le n$, this is a product of $\sum_{\ell=2}^{k-1} h_\ell + (n - 1) \le 2n$ factors whose coefficients are all in $[0,1]$.
Replacing each factor by $1/(1 - \tau) = 1 + \tau + \tau^2 + \cdots$ can only increase the coefficients, so the coefficient of $\tau^{|\alpha|}$ is at most that of $n(1 - \tau)^{-2n}$.
Hence
\[
|f_{z^\alpha}(h)| \le n \binom{2n + |\alpha| - 1}{|\alpha|} \le n (2n)^{|\alpha|}.
\]

Finally, $b_j \ge \frac{1}{2}$ and every monomial of $L_j$ has degree at most $dm$, so
\[
|\widehat y_{ij}(h)|
\le \frac{1}{b_j} \biggl( \sum_\alpha |c_\alpha| \biggr) \max_{|\alpha| \le dm} |f_{z^\alpha}(h)|
\le 2 \cdot (8dm)^{dm} \cdot n (2n)^{dm}
= 2n (16dmn)^{dm}.
\]
Since $k \ge 4$, $d = k - 2$, and $m = \lceil n^{1/d} \rceil \le \min\{n, 2n^{1/d}\}$, we have
\[
\max_{h \in \Hist} |\widehat y_{ij}(h)| \le 2n (16dmn)^{dm} \le (kn)^{1 + 3dm} \le \exp\Bigl( 6kn^{1/(k-2)} \ln(kn) \Bigr).
\qedhere
\]
\end{proof}

Parts~(i) and~(ii) of the proof require only distinct vectors $p_1, \ldots, p_n$ with nonnegative coordinates summing to less than $1$, and our choice of these vectors matters only in Part~(iii).
If these $n$ vectors differed only in one coordinate, $L_j$ would have degree $n - 1$, and the bound on $|\widehat y_{ij}(h)|$ in Part~(iii) would be $n^{\Omega(n)}$ instead of $n^{O(n^{1/(k-2)})}$ for constant $k$.

\subsection{Payoffs of the Anonymous Game}
\label{sec:game}

When player $i$ plays action $a$ and the histogram is $h$, their payoff in the anonymous game is
\[
u_i(a, h) = \frac{1}{2} + v_i(a, h),
\]
where $v_i(a, h) \in \left[-\frac{1}{2}, \frac{1}{2}\right]$ is defined below, and thus $u_i(a, h) \in [0, 1]$.
The shift by $\frac{1}{2}$ preserves payoff differences and hence $\eps$-ANEs.

\paragraph{\boldmath Payoffs of actions $0$ and $1$.}
Recall that a polymatrix mixed strategy profile is a vector $y \in [0,1]^n$.
For each player $i$ and action $a \in \{0,1\}$, we replace each $y_j$ with its estimate $\widehat y_{ij}(h)$ in player $i$'s polymatrix payoff $P_i(a, y_{-i})$ from~\eqref{eq:polymatrix-payoff} to obtain the simulated payoff
\[
\widehat P_i(a, h) = \sum_{j \ne i} \Bigl( \bigl(1 - \widehat y_{ij}(h)\bigr) P_{ij}(a, 0) + \widehat y_{ij}(h) P_{ij}(a, 1) \Bigr).
\]
If $x$ is the encoding of $y$, then by linearity of expectation and Proposition~\ref{prop:decoder},
\begin{equation}
\label{eq:simulated-expectation}
\widehat P_i(a, x_{-i}) = \E\!\left[\widehat P_i(a, H_{-i})\right] = P_i(a, y_{-i}).
\end{equation}

Let
\[
M = \max\Bigl\{ 1, \max_{1 \le i \le n,\, a \in \{0,1\},\, h \in \Hist} \bigl|\widehat P_i(a, h)\bigr| \Bigr\}.
\]
Since the pairwise payoffs lie in $[0,1]$, we have $|\widehat P_i(a, h)| \le n \bigl(1 + 2\max_{j \ne i} |\widehat y_{ij}(h)|\bigr)$ and therefore $M = \exp\bigl(O(kn^{1/(k-2)} \log(kn))\bigr)$ by Proposition~\ref{prop:decoder}.
For each player $i$ and action $a \in \{0,1\}$, we set
\[
v_i(a, h) = \lambda \widehat P_i(a, h),
\]
where the scale $\lambda \in \left(0, \frac{1}{2M}\right]$ is chosen in Section~\ref{sec:composition} to achieve accuracy $\eta$ in the polymatrix game.
These payoffs satisfy $|v_i(a, h)| \le \lambda M \le \frac{1}{2}$.

\paragraph{Payoffs of the extra actions.}
For the rest of Section~\ref{sec:reduction}, we assume that $k \ge 4$ is even and group the extra actions into pairs $(2, 3), (4, 5), \ldots, (k - 2, k - 1)$.
Appendix~\ref{app:odd} explains the modifications for odd $k$.
For each pair $(\ell, \ell + 1)$ and each player $i$, we set
\begin{align*}
v_i(\ell, h) &= \frac{1}{2n} \biggl( h_{\ell+1} - \sum_{j \ne i} p_{j,\ell+1} \biggr), \\
v_i(\ell + 1, h) &= \frac{1}{2n} \biggl( \sum_{j \ne i} p_{j,\ell} - h_\ell \biggr).
\end{align*}
Intuitively, the opposite signs on $h_{\ell+1}$ and $h_\ell$ in the two payoffs are reminiscent of matching pennies.
Action $\ell$ is attractive when player $i$'s opponents play action $\ell + 1$ more often than in the encoding, and action $\ell + 1$ is attractive when they play action $\ell$ less often than in the encoding.
Both payoffs are in $\left[-\frac{1}{2}, \frac{1}{2}\right]$, since each of them is $\frac{1}{2n}$ times the difference of two numbers in $[0, n - 1]$.

\subsection{Approximate Equilibria Are Close to Encodings}
\label{sec:forcing}

We show that every $\eps$-ANE of the anonymous game is close to the encoding of its decoding.

\begin{lemma}
\label{lem:forcing}
Suppose that $24dn^2(\eps + 2\lambda M) \le \frac{1}{4}$.
Let $x$ be an $\eps$-ANE of the anonymous game.
Then
\begin{itemize}
\item[(a)] $x_i(0) + x_i(1) \ge \frac{1}{4}$ for every player $i$, and
\item[(b)] the decoding $y$ of $x$ is defined, and the encoding $\overline{x}$ of $y$ satisfies
\[
\sum_{i=1}^n d_{\mathrm{TV}}(x_i, \overline{x}_i) \le 24dn^2(\eps + 2\lambda M).
\]
\end{itemize}
\end{lemma}

\begin{proof}
Let $\delta_{i,\ell} = x_i(\ell) - p_{i,\ell}$ for each player $i$ and each extra action $\ell$.
Let $\delta_i = (\delta_{i,2}, \ldots, \delta_{i,k-1}) \in \mathbb{R}^d$.
Let $\Delta = \sum_{i=1}^n \|\delta_i\|_1$ be the distance from $x$ to the encoding on the extra actions.
We first show that
\begin{equation}
\label{eq:total-error}
\Delta \le 24dn^2(\eps + 2\lambda M).
\end{equation}
To prove this bound, we apply the $\eps$-ANE condition to a deviation $x'_i$ for each player $i$ and sum the resulting inequalities.
For each player $i$, define $x'_i$ as follows:
\begin{align*}
x'_i(\ell) &= p_{i,\ell} + \frac{1}{4d} \operatorname{sgn}\bigl( v_i(\ell, x_{-i}) \bigr) \quad \text{for } 2 \le \ell \le k-1, \\
x'_i(0) &= 1 - \sum_{\ell=2}^{k-1} x'_i(\ell), \\
x'_i(1) &= 0.
\end{align*}
This is a mixed strategy, since $x'_i(\ell) \ge p_{i,\ell} - \frac{1}{4d} \ge 0$ and $x'_i(0) \ge 1 - \sum_\ell \bigl( p_{i,\ell} + \frac{1}{4d} \bigr) = b_i - \frac{1}{4} \ge \frac{1}{4}$.

Because $x$ is an $\eps$-ANE, the gain when player $i$ switches from $x_i$ to $x'_i$ satisfies
\begin{equation}
\label{eq:deviation}
\begin{split}
\eps
\ge \sum_{a=0}^{k-1} \bigl( x'_i(a) - x_i(a) \bigr) v_i(a, x_{-i})
&\ge \sum_{\ell=2}^{k-1} \left( \frac{1}{4d} \operatorname{sgn}\bigl( v_i(\ell, x_{-i}) \bigr) - \delta_{i,\ell} \right) v_i(\ell, x_{-i}) - 2\lambda M \\
&= \frac{1}{4d} \sum_{\ell=2}^{k-1} |v_i(\ell, x_{-i})| - \sum_{\ell=2}^{k-1} \delta_{i,\ell} v_i(\ell, x_{-i}) - 2\lambda M,
\end{split}
\end{equation}
where we use that $|v_i(a, x_{-i})| \le \lambda M$ for $a \in \{0,1\}$.
Summing~\eqref{eq:deviation} over all players gives
\begin{equation}
\label{eq:summed-deviation}
\frac{1}{4d} \sum_{i=1}^n \sum_{\ell=2}^{k-1} |v_i(\ell, x_{-i})| \le n(\eps + 2\lambda M) + \sum_{i=1}^n \sum_{\ell=2}^{k-1} \delta_{i,\ell} v_i(\ell, x_{-i}).
\end{equation}

We next show that the last term in~\eqref{eq:summed-deviation} is zero.
For each player $i$ and each pair $(\ell, \ell + 1)$ of extra actions, taking expectations in the payoff definitions in Section~\ref{sec:game} gives
\begin{equation}
\label{eq:extra-payoff}
\begin{split}
2n \cdot v_i(\ell, x_{-i}) &= \sum_{j \ne i} x_j(\ell + 1) - \sum_{j \ne i} p_{j,\ell+1} = \sum_{j \ne i} \delta_{j,\ell+1}, \\
2n \cdot  v_i(\ell + 1, x_{-i}) &= \sum_{j \ne i} p_{j,\ell} - \sum_{j \ne i} x_j(\ell) = -\sum_{j \ne i} \delta_{j,\ell}.
\end{split}
\end{equation}
By~\eqref{eq:extra-payoff}, the contribution of each pair $(\ell, \ell + 1)$ to the last term in~\eqref{eq:summed-deviation} is
\begin{equation}
\label{eq:zero-sum}
\sum_i \bigl( \delta_{i,\ell} v_i(\ell, x_{-i}) + \delta_{i,\ell+1} v_i(\ell + 1, x_{-i}) \bigr)
= \frac{1}{2n} \sum_i \sum_{j \ne i} \bigl( \delta_{i,\ell} \delta_{j,\ell+1} - \delta_{i,\ell+1} \delta_{j,\ell} \bigr)
= 0,
\end{equation}
since the terms indexed by $(i,j)$ and $(j,i)$ cancel.

We now consider the left-hand side of~\eqref{eq:summed-deviation}.
For each player $i$, \eqref{eq:extra-payoff} also shows that the values $2n \cdot v_i(\ell, x_{-i})$ for $2 \le \ell \le k-1$ are the coordinates of $\sum_{j \ne i} \delta_j$ up to order and sign.
Hence
\begin{equation}
\label{eq:extra-sum}
2n \sum_{\ell=2}^{k-1} |v_i(\ell, x_{-i})|
= \sum_{\ell=2}^{k-1} \biggl| \sum_{j \ne i} \delta_{j,\ell} \biggr|
= \biggl\| \sum_{j \ne i} \delta_j \biggr\|_1.
\end{equation}
By~\eqref{eq:summed-deviation}, \eqref{eq:zero-sum}, and~\eqref{eq:extra-sum}, we have
\begin{equation}
\label{eq:others-error}
\sum_{i=1}^n \biggl\| \sum_{j \ne i} \delta_j \biggr\|_1 \le 8dn^2(\eps + 2\lambda M).
\end{equation}

By~\eqref{eq:others-error}, to prove~\eqref{eq:total-error} it suffices to show that $\Delta \le 3 \sum_{i=1}^n \bigl\| \sum_{j \ne i} \delta_j \bigr\|_1$.
We apply the triangle inequality to $\delta_i = \sum_{j=1}^n \delta_j - \sum_{j \ne i} \delta_j$ and use $\sum_{j=1}^n \delta_j = \frac{1}{n - 1} \sum_{i=1}^n \sum_{j \ne i} \delta_j$ to obtain
\[
\Delta
= \sum_{i=1}^n \|\delta_i\|_1
\le n \biggl\| \sum_{j=1}^n \delta_j \biggr\|_1 + \sum_{i=1}^n \biggl\| \sum_{j \ne i} \delta_j \biggr\|_1
= \frac{n}{n - 1} \biggl\| \sum_{i=1}^n \sum_{j \ne i} \delta_j \biggr\|_1 + \sum_{i=1}^n \biggl\| \sum_{j \ne i} \delta_j \biggr\|_1
\le 3 \sum_{i=1}^n \biggl\| \sum_{j \ne i} \delta_j \biggr\|_1.
\]
This proves~\eqref{eq:total-error}, so $\Delta \le \frac{1}{4}$ by the hypothesis of the lemma.

Finally, we prove parts~(a) and~(b).
For part~(a), note that for each player $i$
\[
x_i(0) + x_i(1) = 1 - \sum_{\ell=2}^{k-1} x_i(\ell) = 1 - \sum_{\ell=2}^{k-1} (p_{i,\ell} + \delta_{i,\ell}) = b_i - \sum_{\ell=2}^{k-1} \delta_{i,\ell} \ge b_i - \|\delta_i\|_1 \ge \frac{1}{2} - \Delta \ge \frac{1}{4}.
\]

By part~(a), the decoding $y$ of $x$ is defined.
Recall that $\overline{x}$ is the encoding of $y$.
For each player $i$, we have $x_i(\ell) - \overline{x}_i(\ell) = \delta_{i,\ell}$ on each extra action $\ell$.
Both $x_i$ and $\overline{x}_i$ split their probability on actions $0$ and $1$ proportionally to $1 - y_i$ and $y_i$, so we have $\sum_{a \in \{0,1\}} |x_i(a) - \overline{x}_i(a)| = \bigl| \sum_\ell \delta_{i,\ell} \bigr|$.
Hence, by~\eqref{eq:total-error},
\[
\sum_{i=1}^n d_{\mathrm{TV}}(x_i, \overline{x}_i)
= \frac{1}{2} \sum_{i=1}^n \biggl(\biggl| \sum_{\ell=2}^{k-1} \delta_{i,\ell} \biggr| + \|\delta_i\|_1 \biggr)
\le \sum_{i=1}^n \|\delta_i\|_1
= \Delta
\le 24dn^2(\eps + 2\lambda M).
\qedhere
\]
\end{proof}

\subsection{Proof of Theorem~\ref{thm:reduction}}
\label{sec:composition}

We now combine Proposition~\ref{prop:decoder} and Lemma~\ref{lem:forcing} to prove Theorem~\ref{thm:reduction}.

\begin{proofof}{Theorem~\ref{thm:reduction}}
Recall that Section~\ref{sec:game} defines the payoffs of actions $0$ and $1$ in the anonymous game for a scale $\lambda \in \left(0, \frac{1}{2M}\right]$.
To recover an $\eta$-ANE of the polymatrix game, we choose
\begin{equation}
\label{eq:scale}
\lambda = \frac{\eta}{408 dn^2 M^2}
\qquad \text{and} \qquad
\eps = \frac{\lambda \eta}{8}.
\end{equation}

We first check that $\lambda$ and $\eps$ satisfy the hypothesis of Lemma~\ref{lem:forcing}.
By~\eqref{eq:scale} and $\eta \le 1 \le M$, we have
$24dn^2(\eps + 2\lambda M)
= 24\lambda dn^2 \left( \frac{\eta}{8} + 2M \right)
\le 51\lambda dn^2 M
= \frac{\eta}{8M}
\le \frac{1}{4}$.
Let $x$ be an $\eps$-ANE of the anonymous game.
By Lemma~\ref{lem:forcing}, the decoding $y$ of $x$ is defined, and the encoding $\overline{x}$ of $y$ satisfies $\sum_{i=1}^n d_{\mathrm{TV}}(x_i, \overline{x}_i) \le \frac{\eta}{8M}$.

We next compare the simulated payoffs $\widehat P$ at $x$ with the polymatrix payoffs $P$ at $y$.
Fix a player $i$.
Recall that player $i$'s payoff from action $a \in \{0,1\}$ in the anonymous game is $u_i(a, h) = \frac{1}{2} + \lambda \widehat P_i(a, h)$.
Because $\overline{x}$ encodes $y$, we have $\widehat P_i(a, \overline{x}_{-i}) = P_i(a, y_{-i})$ by~\eqref{eq:simulated-expectation}.
The opponents play independently, so their joint action distributions under $x$ and $\overline{x}$ have total variation distance at most $\sum_{j \ne i} d_{\mathrm{TV}}(x_j, \overline{x}_j)$.
By the data processing inequality, taking the histogram cannot increase this total variation distance.
Since $|\widehat P_i(a, h)| \le M$ for every histogram $h$,
\begin{equation}
\label{eq:coupling}
\bigl| \widehat P_i(a, x_{-i}) - P_i(a, y_{-i}) \bigr|
= \bigl| \widehat P_i(a, x_{-i}) - \widehat P_i(a, \overline{x}_{-i}) \bigr|
\le 2M \sum_{j \ne i} d_{\mathrm{TV}}(x_j, \overline{x}_j)
\le 2M \frac{\eta}{8M}
= \frac{\eta}{4}.
\end{equation}

Finally, we show that player $i$ can gain at most $\eta$ by deviating from $y_i$ in the polymatrix game.
Consider moving all the probability that $x_i$ puts on actions $0$ and $1$ to the better of these two actions against $x_{-i}$.
We write $\widehat P_i(y_i, x_{-i}) = (1 - y_i) \widehat P_i(0, x_{-i}) + y_i \widehat P_i(1, x_{-i})$.
Because $x$ is an $\eps$-ANE,
\[
\lambda \bigl( x_i(0) + x_i(1) \bigr) \Bigl( \max_{a \in \{0,1\}} \widehat P_i(a, x_{-i}) - \widehat P_i(y_i, x_{-i}) \Bigr) \le \eps.
\]
By Lemma~\ref{lem:forcing}, $x_i(0) + x_i(1) \ge \frac{1}{4}$, so the difference in parentheses is at most $\frac{4\eps}{\lambda} = \frac{\eta}{2}$ by~\eqref{eq:scale}.
By~\eqref{eq:coupling}, replacing each $\widehat P_i(a, x_{-i})$ with $P_i(a, y_{-i})$ changes both terms by at most $\frac{\eta}{4}$, so
\[
\max_{a \in \{0,1\}} P_i(a, y_{-i}) - P_i(y_i, y_{-i})
\le \frac{\eta}{2} + 2 \cdot \frac{\eta}{4}
= \eta.
\]
Since this holds for every player $i$, $y$ is an $\eta$-ANE of the polymatrix game.

It remains to upper bound $\ln(1/\eps)$ and analyze the running time.
By~\eqref{eq:scale}, $\eps = \Theta\bigl( \frac{\eta^2}{dn^2 M^2} \bigr)$, so
\[
\ln(1/\eps)
= O\bigl( \log M + \log(kn) + \log(1/\eta) \bigr)
= O\bigl( kn^{1/(k-2)} \log(kn) + \log(1/\eta) \bigr),
\]
where the last step uses $M = \exp\bigl(O(kn^{1/(k-2)} \log(kn))\bigr)$ from Section~\ref{sec:game}.

To analyze the running time, we bound the number of arithmetic operations and defer the bit-complexity analysis to Appendix~\ref{app:bits}.
Recall that $k$ is a constant.
The anonymous game has at most $kn^k = \poly(n)$ payoff entries.
Each payoff of an extra action can be computed in $O(n)$ operations.
For actions $0$ and $1$, the main step is to compute the estimates $\widehat y_{ij}(h)$.
Recall from Section~\ref{sec:decoder} that computing $\widehat y_{ij}(h)$ requires only the coefficients of degree at most $dm$ of two functions of $d$ variables, the interpolation polynomial $L_j$ and the generating function $G_h$.
Both are products of $O(n)$ factors, each of which is a constant, a linear polynomial, or a geometric series.
We compute each product one factor at a time, truncating each factor and each partial product at degree $dm$.
Each intermediate result then has at most $(dm + 1)^d = O(n)$ coefficients, so computing each $\widehat y_{ij}(h)$ takes $\poly(n)$ operations.
Given these estimates, each simulated payoff $\widehat P_i(a,h)$ can be computed in $O(n)$ operations.
Since there are at most $2n^k$ simulated payoffs, $M$, $\lambda$, $\eps$, and the payoffs of actions~$0$~and~$1$ can be computed in $\poly(n)$ operations.
The decoding step uses $O(n)$ operations.
\end{proofof}

\section{From \EOL{} to Anonymous Games}
\label{sec:consequences}

In this section, we use our reduction from polymatrix games to anonymous games (Theorem~\ref{thm:reduction}) to establish hardness results.
We show how running times for computing approximate Nash equilibria in anonymous games translate into running times for \EOL{} (Theorem~\ref{thm:eol}) and for all problems in $\classPPAD$ (Corollary~\ref{cor:ppad}).

We begin with a known reduction from \EOL{} to $2$-action polymatrix games~\cite{Rubinstein18}.
The reduction first maps an \EOL{} instance to an approximate Brouwer fixed-point problem, then encodes the fixed-point condition as a generalized circuit, and finally simulates each gate of the circuit with a constant number of players.

\begin{theorem}[\cite{Rubinstein18}]
\label{thm:source}
There is a universal constant $0 < \eta_0 \le 1$ such that the following holds.
Given an \EOL{} instance of description length $s$, one can construct a $2$-action polymatrix game with $\widetilde O(s)$ players and pairwise payoffs in $[0,1]$ such that every $\eta_0$-ANE of the polymatrix game yields a solution to the \EOL{} instance.
Moreover, constructing the polymatrix game and recovering a solution both take polynomial time.
\end{theorem}

By combining Theorems~\ref{thm:source} and~\ref{thm:reduction}, we reduce \EOL{} to computing an $\eps$-ANE of an anonymous game for a sufficiently small $\eps$.
It is known~\cite{ChengDS17} that, for $n$-player anonymous games, an $n^{-(1+c)}$-ANE algorithm (for some constant $c > 0$) can be used to compute an $\eps$-ANE for any $\eps$.
This is done by adding dummy players to increase $n$ and hence improve the accuracy, and showing that they have little effect on the original players.
We defer the proof of Lemma~\ref{lem:padding} to Appendix~\ref{app:consequences}.

\begin{restatable}[\cite{ChengDS17}]{lemma}{lempadding}
\label{lem:padding}
Fix any constants $k \ge 2$, $\gamma \ge 1$, and $c > 0$.
Suppose there is an algorithm that, given any $n$-player $k$-action anonymous game of input size $L$, computes an $n^{-(1+c)}$-ANE in time $\exp\bigl(O((\log L)^\gamma)\bigr)$.
Then there is an algorithm that, given any such game and any accuracy $0 < \eps \le 1$, computes an $\eps$-ANE in time $\exp\bigl(O((\log\frac{L}{\eps})^\gamma)\bigr)$.
\end{restatable}

\subsection{Proofs of Theorem~\ref{thm:eol} and Corollary~\ref{cor:ppad}}
\label{sec:proofs-consequences}

\begin{proofof}{Theorem~\ref{thm:eol}}
Given as input an \EOL{} instance of description length $s$, we first apply Theorem~\ref{thm:source} to construct a $2$-action polymatrix game with $n = \widetilde O(s)$ players.
We then apply Theorem~\ref{thm:reduction} with $\eta = \eta_0$ to obtain an $n$-player $k$-action anonymous game and an accuracy $\eps$.
Since~$k$ and $\eta_0$ are constants, Theorem~\ref{thm:reduction} gives $\ln(1/\eps) = O\bigl( n^{1/(k-2)} \log n + \log(1/\eta_0) \bigr) = \widetilde O(s^{1/(k-2)})$.

Both constructions take polynomial time, so the anonymous game has input size $L = \poly(s)$.
By the hypothesis of Theorem~\ref{thm:eol} and by Lemma~\ref{lem:padding}, we can compute an $\eps$-ANE of the anonymous game in time $\exp\bigl(O((\log\frac{L}{\eps})^\gamma)\bigr) = 2^{\widetilde O(s^{\gamma/(k-2)})}$.
From this $\eps$-ANE, we first recover an $\eta_0$-ANE of the polymatrix game by Theorem~\ref{thm:reduction} and then a solution to the \EOL{} instance by Theorem~\ref{thm:source}.
Each recovery step takes time polynomial in the length of its input, which is at most the running time of the previous steps.
Consequently, the overall running time is $2^{\widetilde O(s^{\gamma/(k-2)})}$.
\end{proofof}

\begin{proofof}{Corollary~\ref{cor:ppad}}
Fix a constant $\delta > 0$ and a problem in $\classPPAD$.
By the definition of $\classPPAD$, there is a polynomial-time reduction that maps every instance of size $s$ to an \EOL{} instance of description length $O(s^a)$ for some constant $a \ge 1$.
Choose a constant $k \ge 4$ large enough that $a/(k-2) < \delta$.

By the hypothesis of Corollary~\ref{cor:ppad}, there is an FPTAS for computing Nash equilibria in anonymous games with $k$ actions.
This FPTAS computes an $n^{-2}$-ANE of any $n$-player $k$-action anonymous game of input size $L$ in time $\poly(L, n^2) = \exp\bigl(O(\log L)\bigr)$, since $n \le L$.
Applying Theorem~\ref{thm:eol} with $\gamma = c = 1$, we can solve the \EOL{} instance in time $2^{\widetilde O(s^{a/(k-2)})}$.
Since $a/(k-2) < \delta$, the overall running time is $\poly(s) + 2^{\widetilde O(s^{a/(k-2)})} = O(2^{s^\delta})$.
\end{proofof}

\section{Open Problems}
\label{sec:open}

By Theorem~\ref{thm:eol}, anonymous games with any fixed number of actions $k \ge 4$ admit no FPTAS unless \EOL{} can be solved in time $2^{\widetilde O(\sqrt{s})}$ on instances of description length $s$.
Liu~\cite{Liu26} rules out an FPTAS for $k = 3$ under the same assumption.
We conclude with the following open question: {\em Is there an FPTAS for computing Nash equilibria in $2$-action anonymous games?}

\section*{Acknowledgements}
We thank Xi Chen for discussions at the early stages of this project.
Yu Cheng was supported in part by NSF Award CAIF-2629360.

An initial version of the reduction in Theorem~\ref{thm:reduction} was obtained using GPT-6 Astra on October 4, 2026.
It involved a more complicated construction with auxiliary players.
The author reworked the key interpolation argument from that version into the proof of Proposition~\ref{prop:decoder}.
The author revised the proofs extensively to simplify their structure and improve their exposition.
GPT-6.2/6.3 Astra and Claude Opus 5.5/5.6 were used to survey related work and polish the text.
The author takes full responsibility for the content of the paper.

\bibliographystyle{alpha}
\bibliography{references}

\newcommand{\etalchar}[1]{$^{#1}$}
\begin{thebibliography}{GMCW19}

\bibitem[AS13]{AzrieliS13}
Yaron Azrieli and Eran Shmaya.
\newblock Lipschitz games.
\newblock {\em Mathematics of Operations Research}, 38(2):350--357, 2013.

\bibitem[BFH09]{BrandtFH09}
Felix Brandt, Felix Fischer, and Markus Holzer.
\newblock Symmetries and the complexity of pure {Nash} equilibrium.
\newblock {\em Journal of Computer and System Sciences}, 75(3):163--177, 2009.

\bibitem[Blo99]{Blonski99}
Matthias Blonski.
\newblock Anonymous games with binary actions.
\newblock {\em Games and Economic Behavior}, 28(2):171--180, 1999.

\bibitem[Blo00]{Blonski00}
Matthias Blonski.
\newblock Characterization of pure strategy equilibria in finite anonymous
  games.
\newblock {\em Journal of Mathematical Economics}, 34(2):225--233, 2000.

\bibitem[Blo05]{Blonski05}
Matthias Blonski.
\newblock The women of {Cairo}: Equilibria in large anonymous games.
\newblock {\em Journal of Mathematical Economics}, 41(3):253--264, 2005.

\bibitem[BPR16]{BabichenkoPR16}
Yakov Babichenko, Christos~H. Papadimitriou, and Aviad Rubinstein.
\newblock Can almost everybody be almost happy?
\newblock In {\em Proceedings of the 7th Innovations in Theoretical Computer
  Science Conference (ITCS)}, pages 1--9, 2016.

\bibitem[CCT17]{ChenCT17}
Xi~Chen, Yu~Cheng, and Bo~Tang.
\newblock Well-supported vs. approximate {Nash} equilibria: Query complexity of
  large games.
\newblock In {\em Proceedings of the 8th Innovations in Theoretical Computer
  Science Conference (ITCS)}, pages 57:1--57:9, 2017.

\bibitem[CDO15]{ChenDO15}
Xi~Chen, David Durfee, and Anthi Orfanou.
\newblock On the complexity of {Nash} equilibria in anonymous games.
\newblock In {\em Proceedings of the 47th Annual ACM Symposium on Theory of
  Computing (STOC)}, pages 381--390, 2015.

\bibitem[CDS17]{ChengDS17}
Yu~Cheng, Ilias Diakonikolas, and Alistair Stewart.
\newblock Playing anonymous games using simple strategies.
\newblock In {\em Proceedings of the 28th Annual ACM-SIAM Symposium on Discrete
  Algorithms (SODA)}, pages 616--631, 2017.

\bibitem[CDT09]{ChenDT09}
Xi~Chen, Xiaotie Deng, and Shang-Hua Teng.
\newblock Settling the complexity of computing two-player {Nash} equilibria.
\newblock {\em Journal of the ACM}, 56(3):14:1--14:57, 2009.

\bibitem[Das08a]{Daskalakis08Thesis}
Constantinos Daskalakis.
\newblock {\em The Complexity of {Nash} Equilibria}.
\newblock PhD thesis, University of California, Berkeley, 2008.

\bibitem[Das08b]{Daskalakis08}
Constantinos Daskalakis.
\newblock An efficient {PTAS} for two-strategy anonymous games.
\newblock In {\em Proceedings of the 4th International Workshop on Internet and
  Network Economics (WINE)}, pages 186--197, 2008.

\bibitem[DDKT16]{DaskalakisDKT16}
Constantinos Daskalakis, Anindya De, Gautam Kamath, and Christos Tzamos.
\newblock A size-free {CLT} for {Poisson} multinomials and its applications.
\newblock In {\em Proceedings of the 48th Annual ACM Symposium on Theory of
  Computing (STOC)}, pages 1074--1086, 2016.

\bibitem[DFHM24]{DeligkasFHM24}
Argyrios Deligkas, John Fearnley, Alexandros Hollender, and Themistoklis
  Melissourgos.
\newblock {Pure-Circuit}: Tight inapproximability for {PPAD}.
\newblock {\em Journal of the ACM}, 71(5):31:1--31:48, 2024.

\bibitem[DFS20]{DeligkasFS20}
Argyrios Deligkas, John Fearnley, and Rahul Savani.
\newblock Tree polymatrix games are {PPAD}-hard.
\newblock In {\em Proceedings of the 47th International Colloquium on Automata,
  Languages, and Programming (ICALP)}, pages 38:1--38:14, 2020.

\bibitem[DGP09]{DaskalakisGP09}
Constantinos Daskalakis, Paul~W. Goldberg, and Christos~H. Papadimitriou.
\newblock The complexity of computing a {Nash} equilibrium.
\newblock {\em SIAM Journal on Computing}, 39(1):195--259, 2009.

\bibitem[DKS16a]{DiakonikolasKS16a}
Ilias Diakonikolas, Daniel~M. Kane, and Alistair Stewart.
\newblock The {Fourier} transform of {Poisson} multinomial distributions and
  its algorithmic applications.
\newblock In {\em Proceedings of the 48th Annual ACM Symposium on Theory of
  Computing (STOC)}, pages 1060--1073, 2016.

\bibitem[DKS16b]{DiakonikolasKS16b}
Ilias Diakonikolas, Daniel~M. Kane, and Alistair Stewart.
\newblock Optimal learning via the {Fourier} transform for sums of independent
  integer random variables.
\newblock In {\em Proceedings of the 29th Annual Conference on Learning Theory
  (COLT)}, pages 831--849, 2016.

\bibitem[DP07]{DaskalakisP07}
Constantinos Daskalakis and Christos~H. Papadimitriou.
\newblock Computing equilibria in anonymous games.
\newblock In {\em Proceedings of the 48th IEEE Symposium on Foundations of
  Computer Science (FOCS)}, pages 83--93, 2007.

\bibitem[DP08]{DaskalakisP08}
Constantinos Daskalakis and Christos~H. Papadimitriou.
\newblock Discretized multinomial distributions and {Nash} equilibria in
  anonymous games.
\newblock In {\em Proceedings of the 49th IEEE Symposium on Foundations of
  Computer Science (FOCS)}, pages 25--34, 2008.

\bibitem[DP09]{DaskalakisP09}
Constantinos Daskalakis and Christos~H. Papadimitriou.
\newblock On oblivious {PTAS}'s for {Nash} equilibrium.
\newblock In {\em Proceedings of the 41st Annual ACM Symposium on Theory of
  Computing (STOC)}, pages 75--84, 2009.

\bibitem[DP15]{DaskalakisP15}
Constantinos Daskalakis and Christos~H. Papadimitriou.
\newblock Approximate {Nash} equilibria in anonymous games.
\newblock {\em Journal of Economic Theory}, 156:207--245, 2015.

\bibitem[DSVV09]{DaskalakisSVV09}
Constantinos Daskalakis, Grant Schoenebeck, Gregory Valiant, and Paul Valiant.
\newblock On the complexity of {Nash} equilibria of action-graph games.
\newblock In {\em Proceedings of the 20th Annual ACM-SIAM Symposium on Discrete
  Algorithms (SODA)}, pages 710--719, 2009.

\bibitem[EY10]{EtessamiY10}
Kousha Etessami and Mihalis Yannakakis.
\newblock On the complexity of {Nash} equilibria and other fixed points.
\newblock {\em SIAM Journal on Computing}, 39(6):2531--2597, 2010.

\bibitem[FMP{\etalchar{+}}26]{FasoulakisMPSY26}
Michail Fasoulakis, Evangelos Markakis, Ioannis Panageas, Christodoulos
  Santorinaios, and Jingming Yan.
\newblock Efficient computation and best-response dynamics in anonymous
  two-action games with linear utilities.
\newblock In {\em Advances in Neural Information Processing Systems (NeurIPS)},
  2026.

\bibitem[GK23]{GoldbergK23}
Paul~W. Goldberg and Matthew Katzman.
\newblock {PPAD}-complete approximate pure {Nash} equilibria in {Lipschitz}
  games.
\newblock {\em Theoretical Computer Science}, 980:114218, 2023.

\bibitem[GMCW19]{GoldbergMW19}
Paul~W. Goldberg, Francisco~J. Marmolejo-Coss{\'{\i}}o, and Zhiwei~Steven Wu.
\newblock Logarithmic query complexity for approximate {Nash} computation in
  large games.
\newblock {\em Theory of Computing Systems}, 63(1):26--53, 2019.

\bibitem[Gol26]{Golowich26}
Noah Golowich.
\newblock The fine-grained complexity of approximate {Nash} equilibrium and
  free games, 2026.
\newblock arXiv:2609.07136.

\bibitem[GT17]{GoldbergT17}
Paul~W. Goldberg and Stefano Turchetta.
\newblock Query complexity of approximate equilibria in anonymous games.
\newblock {\em Journal of Computer and System Sciences}, 90:80--98, 2017.

\bibitem[KT10]{KannanT10}
Ravi Kannan and Thorsten Theobald.
\newblock Games of fixed rank: A hierarchy of bimatrix games.
\newblock {\em Economic Theory}, 42(1):157--173, 2010.

\bibitem[Liu26]{Liu26}
Zhengyang Liu.
\newblock On the limits of anonymity in equilibrium computation, 2026.
\newblock arXiv:2610.16848v2.

\bibitem[LMM03]{LiptonMM03}
Richard~J. Lipton, Evangelos Markakis, and Aranyak Mehta.
\newblock Playing large games using simple strategies.
\newblock In {\em Proceedings of the 4th ACM Conference on Electronic Commerce
  (EC)}, pages 36--41, 2003.

\bibitem[Meh18]{Mehta18}
Ruta Mehta.
\newblock Constant rank two-player games are {PPAD}-hard.
\newblock {\em SIAM Journal on Computing}, 47(5):1858--1887, 2018.

\bibitem[Mil96]{Milchtaich96}
Igal Milchtaich.
\newblock Congestion games with player-specific payoff functions.
\newblock {\em Games and Economic Behavior}, 13(1):111--124, 1996.

\bibitem[OI17]{OrtizI17}
Luis~E. Ortiz and Mohammad~T. Irfan.
\newblock Tractable algorithms for approximate {Nash} equilibria in generalized
  graphical games with tree structure.
\newblock In {\em Proceedings of the 31st AAAI Conference on Artificial
  Intelligence (AAAI)}, pages 635--641, 2017.

\bibitem[Pap94]{Papadimitriou94}
Christos~H. Papadimitriou.
\newblock On the complexity of the parity argument and other inefficient proofs
  of existence.
\newblock {\em Journal of Computer and System Sciences}, 48(3):498--532, 1994.

\bibitem[PR08]{PapadimitriouR08}
Christos~H. Papadimitriou and Tim Roughgarden.
\newblock Computing correlated equilibria in multi-player games.
\newblock {\em Journal of the ACM}, 55(3):14:1--14:29, 2008.

\bibitem[Rub16]{Rubinstein16}
Aviad Rubinstein.
\newblock Settling the complexity of computing approximate two-player {Nash}
  equilibria.
\newblock In {\em Proceedings of the 57th IEEE Symposium on Foundations of
  Computer Science (FOCS)}, pages 258--265, 2016.

\bibitem[Rub18]{Rubinstein18}
Aviad Rubinstein.
\newblock Inapproximability of {Nash} equilibrium.
\newblock {\em SIAM Journal on Computing}, 47(3):917--959, 2018.

\end{thebibliography}

\appendix

\section{Bit Complexity of the Reduction in Section~\ref{sec:reduction}}
\label{app:bits}

Section~\ref{sec:composition} shows that the reduction in Section~\ref{sec:reduction} uses $\poly(n)$ arithmetic operations.
We complete the runtime analysis by showing that all numbers in these operations have bit length polynomial in the input size.
Recall that all numerical inputs are rational numbers encoded in binary.

The main step is to show that each $\widehat y_{ij}(h)$ in Proposition~\ref{prop:decoder} can be computed using rational numbers of bit length $O\bigl(kn^{1/(k-2)} \log(kn)\bigr)$.
It suffices to bound the absolute values of these numbers and their denominators.

We first bound the absolute values.
Recall that $d = k - 2$ and $m = \lceil n^{1/d} \rceil$.
As described in Section~\ref{sec:composition}, we compute $L_j$ and $G_h$ one factor at a time, truncating each factor and each partial product at degree $dm$, and then compute $\widehat y_{ij}(h) = \frac{1}{b_j} \sum_\alpha c_\alpha f_{z^\alpha}(h)$.
In Part~(iii) of the proof of Proposition~\ref{prop:decoder}, we bounded the coefficients of degree at most $dm$ in $L_j$ and $G_h$, as well as $\sum_\alpha |c_\alpha f_{z^\alpha}(h)|$, by $(kn)^{O(dm)}$ using sums and products of absolute values.
Because these bounds are nondecreasing in the number of factors and terms, the $(kn)^{O(dm)}$ bound also holds for every truncated factor, partial product, summand, and partial sum.

We next bound the denominators.
Recall from Section~\ref{sec:setup} that every $p_{t,\ell}$ is an integer multiple of $\frac{1}{4dm}$.
For $L_j(z)$, the two coefficients of each linear factor $(z_\ell - \xi)/(p_{j,\ell} - \xi)$ have a common denominator $4dm|p_{j,\ell} - \xi| \le 4dm$.
The product of these at most $dm$ denominators is a common denominator for all coefficients computed for $L_j$.
For $G_h(w)$, every factor and partial product of $G_h(4dm \cdot w)$ has integer coefficients, since $4dm \cdot p_t$ is an integer vector for every $t$.
Because we truncate at degree $dm$, $(4dm)^{dm}$ is a common denominator for all coefficients computed for $G_h$.
To obtain $f_{z^\alpha}(h)$, we multiply the coefficient of $w^\alpha$ in $G_h$ by $\bigl(\prod_\ell \alpha_\ell!\bigr) / |\alpha|!$, whose denominator divides $(dm)!$ since $|\alpha| \le dm$.
Finally, the denominator of $1/b_j$ divides the integer $4dm \cdot b_j \le 4dm$.
Multiplying the common denominators for $L_j$ and $G_h$ by $(dm)!$ and $4dm \cdot b_j$ gives a common denominator for all numbers in the computation of $\widehat y_{ij}(h)$.
This common denominator is at most $(4dm)^{2dm+1}(dm)!$ and therefore has $O(dm \log(kn)) = O\bigl(kn^{1/(k-2)} \log(kn)\bigr)$ bits.

It remains to bound the bit lengths of the other numbers in the reduction.
Recall that each simulated payoff $\widehat P_i(a, h)$ is a sum of $2(n - 1)$ products of an input payoff with either $\widehat y_{ij}(h)$ or $1 - \widehat y_{ij}(h)$.
Consequently, the simulated payoffs, $M$, $\lambda$, $\eps$, and the payoffs of actions $0$ and $1$ all have bit length polynomial in the input size.
The payoffs of the extra actions have bit length $O(\log(kn))$.
Finally, the decoding $y$ of the given $\eps$-ANE $x$ has bit length at most linear in that of $x$.

\section{The Reduction for an Odd Number of Actions}
\label{app:odd}

We prove Theorem~\ref{thm:reduction} for odd $k \ge 5$.
Given an $n$-player $2$-action polymatrix game, we construct an $n$-player $k$-action anonymous game such that every $\eps$-ANE of the anonymous game yields an $\eta$-ANE of the polymatrix game.
For odd $k$, we slightly modify the encoding and the payoffs of the extra actions.
Under the modified encoding, each player can still estimate their opponents' polymatrix strategies from the histogram as in Proposition~\ref{prop:decoder}.
The main challenge is to enforce the encoding, since we can no longer split the $d = k - 2$ extra actions into pairs as in Section~\ref{sec:reduction}.

We instead use two overlapping pairs $(2, 3)$ and $(2, 4)$, and pair the remaining extra actions.
If we simply gave action $2$ the sum of its payoffs in both pairs, actions $3$ and $4$ would have identical payoffs, and the payoff of action $2$ would depend only on $h_3 + h_4$.
A player could then move probability between actions $3$ and $4$ without changing any opponent's expected payoffs for the extra actions.
To distinguish actions $3$ and $4$, we add a term depending only on $h_3$ to the payoff of action $3$.
This term increases with $h_3$ for players $i < n$ and decreases with $h_3$ for player $n$.
The interaction between player $n$ and players $i < n$ on action $3$ is reminiscent of matching pennies.

\paragraph{Modified encoding.}
Recall from Section~\ref{sec:setup} that every player $i$ is assigned a distinct vector $p_i = (p_{i,2}, \ldots, p_{i,k-1}) \in S^d$, where
\[
m = \lceil n^{1/d} \rceil
\qquad \text{and} \qquad
S = \left\{ \frac{m}{4dm}, \frac{m+1}{4dm}, \ldots, \frac{2m-1}{4dm} \right\} \subseteq \left[ \frac{1}{4d}, \frac{1}{2d} \right].
\]
For each $i < n$, we divide $p_{i,3}$ and $p_{i,4}$ by $4n$.
We keep all other coordinates and $p_n$ unchanged.
Hence the modified coordinates are in $\left[ \frac{1}{16dn}, \frac{1}{8dn} \right]$, while all other coordinates are still in $\left[ \frac{1}{4d}, \frac{1}{2d} \right]$.
The vectors $p_1, \ldots, p_n$ are still distinct.
Let $b_i = 1 - \sum_{\ell=2}^{k-1} p_{i,\ell}$, which is still at least $\frac{1}{2}$.
The encoding of a polymatrix mixed strategy profile $y$ is the anonymous mixed strategy profile $x$ where
\[
x_i(0) = b_i(1-y_i), \qquad x_i(1) = b_i y_i, \qquad
x_i(\ell) = p_{i,\ell} \quad \text{for } 2 \le \ell \le k-1.
\]

Because $p_1, \ldots, p_n$ are distinct and $b_i > 0$ for all $i$, Parts~(i) and~(ii) of the proof of Proposition~\ref{prop:decoder} still give $\E[\widehat y_{ij}(H_{-i})] = y_j$ under the modified encoding.
We discuss the magnitude of $\widehat y_{ij}$ and the bit complexity after proving that the payoffs enforce the encoding.

\paragraph{Modified payoffs.}
As in Section~\ref{sec:game}, the payoff of player $i$ from action $a$ is $u_i(a,h) = \frac{1}{2} + v_i(a,h)$.
With the new estimates $\widehat y_{ij}$, we define $\widehat P_i$, $M$, and $v_i(a,h) = \lambda \widehat P_i(a,h)$ for $a \in \{0,1\}$ as before.
We choose $\lambda \in \left(0, \frac{1}{2M}\right]$ at the end of this appendix.
Let $\rho = \frac{1}{16dn}$, so that $p_{i,3}, p_{i,4} \in [\rho, 2\rho]$ for all $i < n$.
For actions $2$, $3$, and $4$, we set
\begin{align*}
2n \cdot v_i(2, h) &= \biggl( h_3 - \sum_{j \ne i} p_{j,3} \biggr) + \biggl( h_4 - \sum_{j \ne i} p_{j,4} \biggr), \\
2n \cdot v_i(3, h) &= -\biggl( h_2 - \sum_{j \ne i} p_{j,2} \biggr) \pm \rho \biggl( h_3 - \sum_{j \ne i} p_{j,3} \biggr) \qquad \text{($+$ for $i < n$, $-$ for $i = n$)}, \\
2n \cdot v_i(4, h) &= -\biggl( h_2 - \sum_{j \ne i} p_{j,2} \biggr).
\end{align*}
For each of the remaining pairs $(\ell, \ell + 1)$ with odd $\ell \ge 5$, we keep the payoffs of Section~\ref{sec:game}, namely $2n \cdot v_i(\ell, h) = h_{\ell+1} - \sum_{j \ne i} p_{j,\ell+1}$ and $2n \cdot v_i(\ell + 1, h) = \sum_{j \ne i} p_{j,\ell} - h_\ell$.
We check that $|v_i(a,h)| \le \frac{1}{2}$ for $a \in \{2,3,4\}$.
Both $h_3 + h_4$ and $\sum_{j \ne i} (p_{j,3} + p_{j,4})$ are in $[0, n - 1]$, so $|2n \cdot v_i(2,h)| \le n - 1$.
Similarly, $|2n \cdot v_i(3,h)| \le (1 + \rho)(n - 1) \le n$ and $|2n \cdot v_i(4,h)| \le n - 1$.

The modified payoffs enforce the encoding as in Lemma~\ref{lem:forcing}, with $24dn^2$ replaced by $\frac{24dn^2}{\rho^2}$.

\begin{lemma}
\label{lem:odd-forcing}
Let $\rho = \frac{1}{16dn}$ and suppose that $\frac{24dn^2}{\rho^2}(\eps + 2\lambda M) \le \frac{1}{4}$.
Let $x$ be an $\eps$-ANE of the anonymous game defined in this appendix.
Then $x_i(0) + x_i(1) \ge \frac{1}{4}$ for every player $i$, the decoding $y$ of $x$ is defined, and the encoding $\overline{x}$ of $y$ satisfies $\sum_{i=1}^n d_{\mathrm{TV}}(x_i, \overline{x}_i) \le \frac{24dn^2}{\rho^2}(\eps + 2\lambda M)$.
\end{lemma}

\begin{proof}
As in the proof of Lemma~\ref{lem:forcing}, let $\delta_{i,\ell} = x_i(\ell) - p_{i,\ell}$ and $\delta_i = (\delta_{i,2}, \ldots, \delta_{i,k-1})$.
We show that $\Delta = \sum_{i=1}^n \|\delta_i\|_1$ is at most $\frac{24dn^2}{\rho^2}(\eps + 2\lambda M)$.
Lemma~\ref{lem:odd-forcing} then follows from this bound just as Lemma~\ref{lem:forcing} follows from the corresponding inequality~\eqref{eq:total-error}.

Let $V_i = (V_{i,2}, \ldots, V_{i,k-1})$, where $V_{i,\ell} = 2n \cdot v_i(\ell, x_{-i})$.
Taking expectations gives
\begin{equation}
\label{eq:odd-extra-payoff}
\begin{split}
V_{i,2} &= \sum_{j \ne i} \delta_{j,3} + \sum_{j \ne i} \delta_{j,4}, \\
V_{i,3} &= -\sum_{j \ne i} \delta_{j,2} \pm \rho \sum_{j \ne i} \delta_{j,3} \qquad \text{($+$ for $i < n$, $-$ for $i = n$)}, \\
V_{i,4} &= -\sum_{j \ne i} \delta_{j,2}.
\end{split}
\end{equation}
For each remaining pair $(\ell, \ell + 1)$, we have $V_{i,\ell} = \sum_{j \ne i} \delta_{j,\ell+1}$ and $V_{i,\ell+1} = -\sum_{j \ne i} \delta_{j,\ell}$ as before.

For each player $i < n$, consider the deviation to $x'_i$ where
\[
x'_i(\ell) = p_{i,\ell} + \rho \operatorname{sgn}(V_{i,\ell}) \quad \text{for } 2 \le \ell \le k-1, \qquad
x'_i(0) = 1 - \sum_{\ell=2}^{k-1} x'_i(\ell), \qquad x'_i(1) = 0.
\]
This is a mixed strategy, since $p_{i,\ell} \ge \rho$ for every extra action $\ell$ and $\rho d \le b_i$.
We kept $p_n$ unchanged, so player $n$ can use the same deviation with $\frac{1}{4d}$ in place of $\rho$.

The $\eps$-ANE condition gives $\sum_{a=0}^{k-1} \bigl(x'_i(a) - x_i(a)\bigr) v_i(a,x_{-i}) \le \eps$.
The terms for actions $0$ and $1$ sum to at least $-2\lambda M$.
Therefore, for each $i < n$,
\[
2n(\eps + 2\lambda M)
\ge \sum_{\ell=2}^{k-1} \bigl(x'_i(\ell) - x_i(\ell)\bigr) V_{i,\ell}
= \sum_{\ell=2}^{k-1} \bigl(\rho \operatorname{sgn}(V_{i,\ell}) - \delta_{i,\ell}\bigr) V_{i,\ell}
= \rho \|V_i\|_1 - \delta_i^\top V_i.
\]
The same inequality holds for player $n$ with $\frac{1}{4d}\|V_n\|_1$ instead of $\rho \|V_n\|_1$.
Summing over players gives
\begin{equation}
\label{eq:odd-deviation}
\rho \sum_{i < n} \|V_i\|_1 + \frac{1}{4d} \|V_n\|_1
\le 2n^2(\eps + 2\lambda M) + \sum_{i=1}^n \delta_i^\top V_i.
\end{equation}

We next bound $\sum_{i=1}^n \delta_i^\top V_i$ in~\eqref{eq:odd-deviation}.
By~\eqref{eq:odd-extra-payoff}, the contribution of the pair $(2, 3)$ to this sum is $\sum_i \sum_{j \ne i} (\delta_{i,2}\delta_{j,3} - \delta_{i,3}\delta_{j,2}) = 0$.
This cancellation applies to each pair separately, even though $(2,3)$ and $(2,4)$ share action $2$.
This leaves only the terms involving $\rho$ in~\eqref{eq:odd-extra-payoff}.
For each $i < n$, player $i$'s term $\rho \delta_{i,3}\delta_{n,3}$ and player $n$'s term $-\rho \delta_{n,3}\delta_{i,3}$ cancel.
Consequently,
\[
\sum_{i=1}^n \delta_i^\top V_i
= \rho \sum_{i < n} \sum_{\substack{j < n \\ j \ne i}} \delta_{i,3}\delta_{j,3}
= \rho \biggl( \sum_{i < n} \delta_{i,3} \biggr)^2 - \rho \sum_{i < n} \delta_{i,3}^2
\le \rho \biggl( \sum_{i < n} \delta_{i,3} \biggr)^2.
\]

We show that $\rho \bigl( \sum_{i < n} \delta_{i,3} \bigr)^2 \le \frac{1}{8d}\|V_n\|_1$, half of the term $\frac{1}{4d}\|V_n\|_1$ on the left-hand side of~\eqref{eq:odd-deviation}.
This is precisely the reason we scaled down $p_{i,3}$ and $p_{i,4}$ for all $i < n$.
Below we use~\eqref{eq:odd-extra-payoff} and $\delta_{i,3}, \delta_{i,4} \in [-2\rho, 1]$ for all $i < n$.

We write $\rho \bigl( \sum_{i < n} \delta_{i,3} \bigr)^2 = \bigl| \sum_{i < n} \delta_{i,3} \bigr| \cdot \rho \bigl| \sum_{i < n} \delta_{i,3} \bigr|$ and upper bound the two factors.
We have $-2\rho n \le \sum_{i < n} \delta_{i,3} = V_{n,2} - \sum_{i < n} \delta_{i,4} \le V_{n,2} + 2\rho n$ and therefore $\bigl| \sum_{i < n} \delta_{i,3} \bigr| \le |V_{n,2}| + 2\rho n$.
We also have $|V_{n,3} - V_{n,4}| = \rho \bigl| \sum_{i < n} \delta_{i,3} \bigr| \le \rho \sum_{i < n} |\delta_{i,3}| \le \rho n$.
Consequently,
\[
\rho \biggl( \sum_{i < n} \delta_{i,3} \biggr)^2
\le \bigl( |V_{n,2}| + 2\rho n \bigr) |V_{n,3} - V_{n,4}|
\le \rho n |V_{n,2}| + 2\rho n |V_{n,3} - V_{n,4}|
\le 2\rho n \|V_n\|_1
= \frac{1}{8d} \|V_n\|_1.
\]
Substituting this bound into~\eqref{eq:odd-deviation} and using $\rho \le \frac{1}{8d}$ gives
\begin{equation}
\label{eq:odd-sum}
\rho \sum_{i=1}^n \|V_i\|_1 \le 2n^2(\eps + 2\lambda M).
\end{equation}

To bound $\Delta$, we use the inequality $\Delta \le 3 \sum_{i=1}^n \bigl\| \sum_{j \ne i} \delta_j \bigr\|_1$ from the proof of Lemma~\ref{lem:forcing}.
By~\eqref{eq:odd-extra-payoff},
\[
\sum_{j \ne i} \delta_{j,2} = -V_{i,4}, \qquad
\biggl| \sum_{j \ne i} \delta_{j,3} \biggr| = \frac{1}{\rho} |V_{i,3} - V_{i,4}|, \qquad
\sum_{j \ne i} \delta_{j,4} = V_{i,2} - \sum_{j \ne i} \delta_{j,3}.
\]
For the remaining pairs, the coordinates of $\sum_{j \ne i} \delta_j$ are those of $V_i$ up to order and sign.
Therefore,
\[
\biggl\| \sum_{j \ne i} \delta_j \biggr\|_1
\le \|V_i\|_1 + 2 \biggl| \sum_{j \ne i} \delta_{j,3} \biggr|
= \|V_i\|_1 + \frac{2}{\rho} |V_{i,3} - V_{i,4}|
\le \frac{3}{\rho} \|V_i\|_1.
\]
Summing over players and using~\eqref{eq:odd-sum}, we obtain
\[
\Delta
\le \frac{9}{\rho} \sum_{i=1}^n \|V_i\|_1
\le \frac{18n^2}{\rho^2}(\eps + 2\lambda M)
\le \frac{24dn^2}{\rho^2}(\eps + 2\lambda M).
\qedhere
\]
\end{proof}

\paragraph{Completing the proof.}
We first bound the magnitude of the estimates $\widehat y_{ij}$ and the bit complexity of computing them.
Recall that $S_\ell = \{p_{1,\ell}, \ldots, p_{n,\ell}\}$.
We have $S_\ell \subseteq \frac{1}{4n}S \cup \{p_{n,\ell}\}$ for $\ell \in \{3,4\}$, and $S_\ell \subseteq S$ for all other extra actions.
Thus each $S_\ell$ consists of at most $|S| + 1 = m + 1$ integer multiples of $\frac{1}{16dmn}$.
Consequently, $L_j$ still has at most $dm$ linear factors, and the sum of the absolute values of the coefficients of each factor is at most $32dmn$ instead of $8dm$.
Part~(iii) of the proof of Proposition~\ref{prop:decoder} therefore gives $\max_{h \in \Hist} |\widehat y_{ij}(h)| \le \exp\bigl(O(kn^{1/(k-2)} \log(kn))\bigr)$.
The analysis in Appendix~\ref{app:bits} also applies with $4dm$ replaced by $16dmn$.

Finally, we set $\lambda = \frac{\rho^2 \eta}{408dn^2 M^2}$, which is $\rho^2$ times the value in~\eqref{eq:scale}, and keep $\eps = \lambda\eta/8$.
We have $\frac{24dn^2}{\rho^2}(\eps + 2\lambda M) \le \frac{51\lambda dn^2 M}{\rho^2} = \frac{\eta}{8M} \le \frac{1}{4}$.
Hence the proof in Section~\ref{sec:composition} applies with Lemma~\ref{lem:odd-forcing} in place of Lemma~\ref{lem:forcing}.
Since $1/\rho = 16dn$, the rescaling increases $\ln(1/\eps)$ by only $O(\log(kn))$, so the bound in Theorem~\ref{thm:reduction} still holds.

\section{Omitted Proof from Section~\ref{sec:consequences}}
\label{app:consequences}

\lempadding*

\begin{proof}
Let $N = n + \lceil (3/\eps)^{1/c} \rceil$.
We add $N - n$ dummy players, each of whom receives payoff $1$ for action $0$ and payoff $0$ for every other action.
For each original player, we subtract $N - n$ from the count of action $0$ in the observed histogram and evaluate the original payoff function at the resulting histogram.
If the resulting count is negative, we set the payoff to $0$.
We run the assumed algorithm on the padded game and output the mixed strategy profile of the original players.

We first show that the output is an $\eps$-ANE of the original game.
In the $N^{-(1+c)}$-ANE of the padded game, each dummy player chooses an action other than $0$ with probability at most $N^{-(1+c)}$.
By a union bound, the probability that all dummy players choose action $0$ is at least $1 - N^{-c}$.
Consider the same realization of the original players' actions in both games.
Whenever all dummy players choose action $0$, each original player's payoff is the same in both games.
Since payoffs are in~$[0,1]$, each original player's expected and best-response payoffs change by at~most $N^{-c}$.
Therefore, each player can gain at most $N^{-(1+c)} + 2N^{-c} \le 3N^{-c} \le \eps$ by deviating in the original game.

We next bound the running time.
Since $n \le L$ and $c$ is a constant, we have $N = \poly(L/\eps)$.
The padded game has at most $kN^k$ payoff entries, each of which is $0$, $1$, or a payoff entry of the original game.
Since $k$ is a constant, the padded game has input size $\poly(L/\eps)$ and can be constructed in time $\poly(L/\eps)$.
The overall running time is $\poly(L/\eps) + \exp\bigl(O((\log\frac{L}{\eps})^\gamma)\bigr) = \exp\bigl(O((\log\frac{L}{\eps})^\gamma)\bigr)$, where we use $\gamma \ge 1$.
\end{proof}

\end{document}